%% file: kpht.tex
\documentclass[a4paper,UKenglish,cleveref, autoref, thm-restate]{article}

\usepackage{authblk}
\usepackage{amssymb}
\usepackage{amsmath}
\usepackage{amsthm} 
\usepackage{bm}
\usepackage{graphicx}
\usepackage{amsthm}     
\usepackage{color}
\usepackage{enumerate}
\usepackage{tikz}
\usetikzlibrary{calc} 

\usepackage{mathtools}
\usepackage{scalerel} 
\usepackage{mathtools}

\usepackage{booktabs} 

\input{macros_kpht}

\title{The Decision Problem in Fragments of Logic\footnote{To appear in
Lev Beklemishev, Johan van Benthem, Patrick Blackburn, Balder ten Cate,
Wesley Holliday, Fenrong Liu and Frank Wolter (eds.):
{\em Contemporary Modal Logic}.}} 

\author[1]{Emanuel Kiero{\'{n}}ski\thanks{kiero@cs.uni.wroc.pl}}
\author[2,3]{Ian Pratt-Hartmann\thanks{ian.pratt@manchester.ac.uk}}
\author[3]{Lidia Tendera\thanks{tendera@uni.opole.pl}}

\affil[1]{University of Wroc\l{}aw, Poland}
\affil[2]{University of Manchester}
\affil[3]{University of Opole}

\date{}

\begin{document}

\bibliographystyle{plainurl}





\maketitle

\begin{abstract}
The framework of possible-world semantics yields a natural translation from many systems of  modal logic into first-order logic and its variants. The images of these
translations can be extended in various ways without losing certain desirable model-theoretic and computational properties, first and foremost, the decidability of the satisfiability problem. This chapter surveys 
the resulting fragments of (mostly) first-order logic, with particular focus on computational questions.\\
\ \\
ACM Classification F.4.1
\end{abstract}

\section{\textit{Introduction}}
\label{sec:intro}
\input{intro.tex}
\section{\textit{Preliminaries}}
\label{sec:preliminaries}
\input{preliminaries.tex}

\section{\textit{Basic fragments decidable for satisfiability}}
\label{sec:overview}
\input{overview.tex}

\section{\textit{Combinations}}
\label{sec:combinations}
\input{combinations.tex}

\section{\textit{Counting quantifiers}}
\label{sec:counting}
\input{counting.tex}

\section{\textit{Semantic constraints}}
\label{sec:semanticConstraints}
\input{semanticConstraints.tex}

\section{\textit{Fixpoint logics}}
\label{sec:fixedPoints}

\input{fixedPoints.tex}

\section{\textit{Beyond satisfiability}}
\label{sec:beyondSat}
\input{beyondSat.tex}

\bibliography{kpht_compact}

\end{document}

%% file: macros_kpht.tex
\newtheorem{theorem}{Theorem}
\newtheorem{lemma}{Lemma}
\newtheorem{corollary}{Corollary}
\newtheorem{claim}{Claim}

\theoremstyle{definition}
\newtheorem{definition}{Definition}

\newcommand{\ignore}[1]{}

\newcommand{\TGF}{\ensuremath{\mathcal{TGF}}}  
\newcommand{\GFU}{\ensuremath{\mathcal{GFU}}}  
\newcommand{\UNFO}{\ensuremath{\mathcal{UNFO}}}  
\newcommand{\GNFO}{\ensuremath{\mathcal{GNFO}}}  
\newcommand{\UFOne}{\ensuremath{\mathcal{UF}_1}}  
\newcommand{\MK}{\ensuremath{\bar{\mathcal{K}}}}  
\newcommand{\CMK}{\ensuremath{\overline{\mathcal{DK}}}}  

\newcommand{\NONSAFE}[1]{\ensuremath{\text{Non-Safe} \langle {#1} \rangle}}
\newcommand{\NOWITNESS}[1]{\ensuremath{\text{No-Witness} \langle {#1} \rangle}}
\newcommand{\Prob}{\ensuremath{\text{Prob}}}

\newcommand{\UU}{U} 

\newcommand{\type}[2]{{\rm tp}^{#1}[#2]}

\newcommand{\cC}{\ensuremath{\mathcal{C}}}  %
\newcommand{\cE}{\ensuremath{\mathcal{E}}}  
\newcommand{\cH}{\ensuremath{\mathcal{H}}}  
\newcommand{\cL}{\ensuremath{\mathcal{L}}}  
\newcommand{\cT}{\mathcal{T}}               
\newcommand{\cV}{\ensuremath{\mathcal{V}}}  

\newcommand{\fA}{\ensuremath{\mathfrak{A}}} 
\newcommand{\fB}{\ensuremath{\mathfrak{B}}} 
\newcommand{\fC}{\ensuremath{\mathfrak{C}}} 
\newcommand{\fG}{\ensuremath{\mathfrak{G}}} 

\newcommand{\fh}{\mathfrak{h}}%
\newcommand{\ft}{\ensuremath{\mathfrak{t}}} 
\newcommand{\N}{\ensuremath{\mathbb{N}}} 
\newcommand{\Q}{\ensuremath{\mathbb{Q}}} 

\newcommand{\set}[1]{\ensuremath{\{ #1 \}}} 
\newcommand{\tuple}[1]{\langle#1\rangle}    
\newcommand{\sizeof}[1]{|\!|#1|\!|}         

\newcommand{\vars}{\ensuremath{\mbox{\rm vars}}}  
\newcommand{\width}{\ensuremath{\mbox{\rm width}}}  

\newcommand{\tp}{\ensuremath{\mbox{\rm tp}}}          
\newcommand{\restr}{\!\!\restriction\!\!}

\newcommand{\Hist}{\ensuremath{\mbox{\rm Hist}}}      

\newcommand{\sttp}{\ensuremath{\mbox{\rm st}}}        

\newcommand{\FO}{\ensuremath{\mathcal{FO}}}  
\newcommand{\FOk}{\ensuremath{\mathcal{FO}^k}}  
\newcommand{\FOt}{\ensuremath{\mathcal{FO}^2}}  

\newcommand{\FOMon}{\ensuremath{\mathcal{FO}_{\mathrm{Mon}}}}  

\newcommand{\FOtEk}{\ensuremath{\mathcal{FO}^2k\mbox{\rm E}}} 
\newcommand{\FOtEt}{\ensuremath{\mathcal{FO}^22\mbox{\rm E}}} 

\newcommand{\FOtTk}{\ensuremath{\mathcal{FO}^2k\mbox{\rm T}}} 
\newcommand{\FOtTt}{\ensuremath{\mathcal{FO}^22\mbox{\rm T}}} 
\newcommand{\FOtTo}{\ensuremath{\mathcal{FO}^21\mbox{\rm T}}} 

\newcommand{\FOtLk}{\ensuremath{\mathcal{FO}^2k\mbox{\rm L}}} 
\newcommand{\UNFOTR}{\ensuremath{\UNFO\mbox{+\rm TR}}} 
\newcommand{\UNFOEQ}{\ensuremath{\UNFO\mbox{+\rm EQ}}} 

\newcommand{\GF}{\ensuremath{\mathcal{GF}}}  
\newcommand{\GFk}{\ensuremath{\mathcal{GF}^k}}  
\newcommand{\GFt}{\ensuremath{\mathcal{GF}^2}}  

\newcommand{\GFtEo}{\ensuremath{\mathcal{GF}^21\mbox{\rm E}}} 
\newcommand{\GFtEt}{\ensuremath{\mathcal{GF}^22\mbox{\rm E}}} 
\newcommand{\GFtTo}{\ensuremath{\mathcal{GF}^21\mbox{\rm T}}} 
\newcommand{\GFtTt}{\ensuremath{\mathcal{GF}^22\mbox{\rm T}}} 

\newcommand{\Co}{\ensuremath{\mathcal{C}^1}}
\newcommand{\Ct}{\ensuremath{\mathcal{C}^2}}
\newcommand{\CtoE}{\ensuremath{\mathcal{C}^21\mbox{\rm E}}}

\newcommand{\GCt}{\ensuremath{\mathcal{GC}^2}} 
\newcommand{\mK}{\ensuremath{\mathrm{K}}}       

\newcommand{\GrmK}{\ensuremath{\mbox{\rm GrK}}}     

\newcommand{\FL}{\ensuremath{\mathcal{FL}}}          
\newcommand{\FLv}[1]{\ensuremath{\mathcal{FL}^{#1}}} 

\newcommand{\AF}{\ensuremath{\mathcal{AF}}}          

\newcommand{\LFP}{\ensuremath{\mathcal{LFP}}}  
\newcommand{\GFP}{\ensuremath{\mathcal{GFP}}}  
\newcommand{\GNFP}{\ensuremath{\mathcal{GNFP}}}  
\newcommand{\GNFPUP}{\ensuremath{\mathcal{GN}\mathcal{FP}_{param}}}  
\newcommand{\FOTC}{\ensuremath{\FO\mbox{\rm (TC)}}}  
\newcommand{\GNFTC}{\ensuremath{\GNFO\mbox{\rm (TC)}}}  
\newcommand{\UNFP}{\ensuremath{\mathcal{UNFP}}}  
\newcommand{\UNFPUP}{\ensuremath{\mathcal{UNFP}_{param}}}  

\newcommand{\lfpp}[3]{\ensuremath{\mbox{\bf lfp}_{#1}^{#2}\,#3}}

\newcommand{\gfpp}[3]{\ensuremath{\mbox{\bf gfp}_{#1}^{#2}\,#3}}

\newcommand{\LogSpace}{\textsc{LogSpace}}
\newcommand{\NLogSpace}{\textsc{NLogSpace}}

\newcommand{\NPTime}{\textsc{NPTime}}

\newcommand{\PTime}{\textsc{PTime}}
\newcommand{\PSpace}{\textsc{PSpace}}

\newcommand{\ExpTime}{\textsc{ExpTime}}
\newcommand{\TwoExpTime}{\ensuremath{\textsc{2-ExpTime}}}
\newcommand{\TwoNExpTime}{\ensuremath{\textsc{2-NExpTime}}}
\newcommand{\ThreeExpTime}{\ensuremath{\textsc{3-ExpTime}}}

\newcommand{\NExpTime}{\textsc{NExpTime}}

\newcommand{\APSpace}{\textsc{APSpace}}

\newcommand{\Tower}{\textsc{Tower}}

\newcommand{\Sat}{\ensuremath{\mbox{\rm Sat}}}
\newcommand{\FinSat}{\ensuremath{\mbox{\rm FinSat}}}

	\definecolor{CornflowerBlue}{cmyk}{0.65,0.13,0,0}
\definecolor{myGray}          {cmyk}{0,0,0,0.30}
\tikzset{->-/.style={decoration={
  markings,
  mark=at position #1 with {\arrow{>}}},postaction={decorate}}}
\tikzset{-<-/.style={decoration={
  markings,
  mark=at position #1 with {\arrow{<}}},postaction={decorate}}}
  
\tikzset{-|>-/.style={decoration={
    markings,
    mark=at position #1 with {\arrow{open triangle 60}}},postaction={decorate}}}

%% file: intro.tex
\label{kpht:sec:intro}
Saul~Kripke's  article {\em Semantical Considerations on Modal Logic}~\cite{kpht:kripke63}
is rightly celebrated as a watershed in the history of modal logic.
The semantic framework constructed there asks us to imagine a multiverse of `worlds', linked to each other by a binary relation of `accessibility'. To say that a formula $ \Box \phi$ ({\em necessarily} $\phi$) is true at some world $w$ in this multiverse is to say that $\phi$ is true at all worlds accessible
from $w$; to say that $\Diamond \phi$ ({\em possibly} $\phi$) is true at $w$ is to say that $\phi$ is true
at some such worlds. Perhaps the most immediately compelling feature of this approach is 
the natural correspondence it establishes between various modal axiom-schemata on the one hand and properties of the accessibility relation on the other. 
Thus, the axiom schema $\Box p \rightarrow p$ corresponds to the reflexivity of accessibility,
$\Box p \rightarrow \Box\Box p$ to transitivity, and so on.
In this way, 
a tangle of hitherto competing axiom systems  motivated by vague philosophical intuitions was organized into a unitary semantic framework amenable to mathematical analysis. 

A further product of Kripke's approach, however,  is the natural embedding it suggests of propositional modal logic into first-order logic. 
Re-writing any proposition letter $p$ as a unary predicate $P$ interpreted over a domain of possible worlds, 
and employing a binary predicate $R$ to represent the accessibility relation, we recursively define the map $\cdot ^\#$ from the language of propositional modal logic to first-order logic by the clauses
\begin{align*}
	& p^\#  \coloneqq Px \qquad & & \text{$p$ a proposition letter} \\
	& (\phi \wedge \psi)^\# \coloneqq \phi^\# \wedge \psi^\# \qquad & &\text{similarly for $\vee$, $\neg$, etc.}\\
	& (\Box \phi)^\# \coloneqq \forall y (Rxy \rightarrow (\phi^\#)^*) & \ \\
	& (\Diamond \phi)^\# \coloneqq \exists y (Rxy \wedge (\phi^\#)^*), \qquad & \ 
\end{align*}
where $\psi^*$ denotes the result of transposing the variables $x$ and $y$ in any first-order formula $\psi$.
Thus, for example:
\begin{align}
& ( p \wedge \Diamond \neg p)^\# = Px  \wedge \exists y (Rxy \wedge \neg Py)
\label{kpht:eq:standardTrans1}\\
& \big(q \vee  \Box(p \wedge \Diamond \neg p) \big)^\# = 
Qx \vee \forall y \big(Rxy \rightarrow 
(Py \wedge \exists x (Ryx \wedge \neg Px))).
\label{kpht:eq:standardTrans2}
\end{align}
Taking, as our starting point, the basic propositional modal logic K (characterized by the absence of any conditions on the accessibility relation),  it is straightforward to see that a  formula $\phi$ is satisfiable in this logic if and only if its first-order translation $\phi^\#$
is satisfiable in the usual sense of first-order logic. This translation can be extended---in the obvious fashion---to modal logics featuring universal modalities, inverse modalities, and indeed to multi-modal logics. Furthermore, modal logics characterized 
by certain frame conditions can also be translated in this way. Consider, for example, the propositional modal logic K4,
characterized by requiring that the accessibility relation be
transitive. Satisfiability of  
a formula $\phi$ in K4 is equivalent to satisfiability of the first-order formula
$\phi^\# \wedge \forall x y z (Rxy \wedge Ryz \rightarrow Rxz)$, and similarly for any normal modal logic whose axiom schemata correspond to conditions on accessibility that are first-order expressible. 

The translation $\cdot^\#$ given above maps propositional modal logic into a
subset---or, as we shall say, {\em fragment}---of first-order logic, and it is natural to ask what special properties this fragment enjoys.
There are many ways to approach this question, but in this chapter, we do so from a computational standpoint. 
In their {\em Grundlagen der theoretischen Logik}~\cite{kpht:ha28}, D.~Hilbert and W.~Ackermann asked whether an algorithm exists to determine the satisfiability of an arbitrary formula of first-order logic, a task they termed the {\em Entscheidungsproblem} (decision problem). This question was answered negatively
by A.~Church and A.~Turing in 1936: 
reconstructing the notion of an algorithm in terms of the (now generally accepted) paradigm of Turing machines, 
there is no algorithm which, given a first-order formula $\phi$, determines whether $\phi$ is satisfiable. 
On the other hand, various special cases of the \textit{Entscheidungsproblem} had by that time already been investigated and shown to have a positive answer. Thus, 
Hilbert and Ackermann's problem became a {\em classification problem}:
for  \textit{which fragments} of first-order logic, we ask, is satisfiability decidable? 
Here the standard translation from propositional modal logic to first-order logic provides a rich seam of possibilities. Since the satisfiability problem for basic propositional modal logic K is decidable, the image of the function $\cdot^\#$ defined above immediately yields a decidable first-order fragment. The question arises: how might this observation be generalized? The answer forms the topic of this chapter.

In Computer Science, one is frequently interested in whether a formula is satisfiable under the added restriction that the domain of quantification is \textit{finite}. Satisfiability over finite domains trivially implies satisfiability, but not, in general, conversely. And
since finiteness is not first-order expressible, Hilbert and Ackermann's \textit{Entscheidungsproblem} has a natural finitary analogue: does there exist an algorithm to determine the \textit{finite} satisfiability of an arbitrary formula of first-order logic? This too was answered negatively,
by Trakhtenbrot~\cite{kpht:trakhtenbrot50}, which again presents us with a classification problem: for  \textit{which fragments} of first-order 
logic does such an algorithm exist? Or again: for which fragments do the two problems coincide? These issues too will be addressed in the sequel. 
Frequently, the matter is posed in a dual form. A sentence of some logic (a formula with no free variables) is {\em valid} if it is true in all structures, and  
{\em finitely valid} if it is true in all finite structures.  More, generally, a sentence $\phi$ ({\em finitely}) {\em entails} a sentence $\psi$ if  
any (finite) structure in which $\phi$ is true is one in which $\psi$ is true. Thus, we may seek an algorithm to determine, for a given $\phi$ and $\psi$ belonging to some logical fragment, whether $\phi$ {entails} $\psi$. For fragments closed under the operations of negation and conjunction,
this entailment problem trivially reduces to the (complement) of the satisfiability problem; similarly for its finite analogue. 

%% file: preliminaries.tex

We assume familiarity with the syntax and semantics of first-order logic, here denoted $\FO$. We employ fraktur letters $\fA, \fB, \dots$ to denote structures, 
and the corresponding Roman letters $A, B, \dots$ to denote their respective domains.
The {\em signature} of a formula $\phi$ is the set of non-logical terms (predicates, individual constants and function-symbols) occurring in $\phi$. The set of free variables of $\phi$ is denoted $\vars(\phi)$. If $\bar{x}$ is a tuple of distinct variables, $\phi(\bar{x})$ a formula whose free variables are confined to $\bar{x}$, $\fA$ a structure interpreting the signature of $\phi$, and $\bar{a}$ a tuple of elements from $A$ of the same arity as $\bar{x}$, then we write $\fA \models \phi(\bar{a})$ to indicate that $\phi$ is satisfied in $\fA$ under any assignment taking the variables $\bar{x}$ (in order) to the elements $\bar{a}$. In the special case where $\phi$ is a \textit{sentence} (i.e.~a formula with no free variables), we simply write $\fA \models \phi$ and say that $\phi$ is {\em true} in $\fA$ or that $\fA$ {\em is a model of} $\phi$. Structures are always assumed to be non-empty. A sentence is \textit{satisfiable} if it has a model, and \textit{finitely satisfiable} if it has a finite model.
A formula with free variables is ({\em finitely}) {\em satisfiable} 
if its existential closure---i.e.~the result of existentially quantifying all free variables---is (finitely) satisfiable, and
({\em finitely}) {\em valid} if its negation is not (finitely) satisfiable.
A \textit{fragment} of first-order logic is a  subset $\cL \subseteq \FO$. The \textit{satisfiability problem} for $\cL$, denoted $\Sat(\cL)$, is the following problem: given a formula
$\phi \in \cL$, return ``Yes'' if $\phi$ is satisfiable; ``No'' otherwise. Similarly for the \textit{finite satisfiability problem}, denoted $\FinSat(\cL)$. A first-order fragment $\cL$ is said to have the {\em finite model property} if every satisfiable formula is finitely satisfiable, equivalently, if the problems $\Sat(\cL)$ and $\FinSat(\cL)$ coincide. It is an immediate consequence of the existence of sound and complete axiom systems for determining validity in $\FO$ that, if $\cL$ has the finite model property, then
$\Sat(\cL)$ is decidable. If $\phi$ is a formula, $\sizeof{\phi}$ denotes the length (number of symbols in)  of $\phi$ under any standard encoding, and similarly for sets of formulas. If $\fA$ is a structure and $B \subseteq A$, we denote by $\fA \restr B$ the restriction of $\fA$ to the domain $B$.

An {\em atomic formula} (or {\em atom}) is a formula of the form
$P\bar{t}$, where $\bar{t}$ is a tuple of terms. A \textit{literal} is an atom or a negated atom.  A \textit{clause} is a disjunction of finitely many (possibly zero) literals, where the disjunction of zero literals is identified with the falsum, $\bot$.  We shall frequently be concerned with purely relational signatures (no individual constants or function symbols).
In that case,
a $k$-\textit{atom} ($k$-\textit{literal}) is one whose variables are among ${x_1, \dots, x_k}$ (where $k \geq 0$); by a
a $k$-\textit{type}, we mean a maximal consistent set of $k$-literals containing $x_i \not= x_j$ for all $1 \le i < j \le k$. If $\fA$ is a structure and $\bar{a}$ a $k$-tuple of distinct elements from its domain, $A$, there is a unique $k$-type satisfied by $\bar{a}$ in $\fA$, denoted $\tp^\fA[\bar{a}]$. 
We shall be exclusively concerned with \textit{finite} signatures in this chapter; over a finite relational signature,
any $k$-type is finite, and we freely identify it with the conjunction of its elements (i.e.~we treat it as a formula). 

By a {\em problem}, we shall always understand a {\em decision problem}---i.e.~one which has a Yes/No answer. A \textit{decidable}
problem is one that can be answered by a deterministic Turing machine
guaranteed to halt on all inputs. A problem is {\em elementary} if, given an input of size $n$, it can be decided by a Turing machine running in time $f(n)$, where $f$ is a function bounded by some tower of exponentials ($2^n, 2^{2^n}, 2^{2^{2^n}}$ etc.) of fixed height $k$; otherwise, \textit{non-elementary}. We assume familiarity with the standard hierarchy of complexity classes $\LogSpace \subseteq \NLogSpace \subseteq \PTime  \subseteq \NPTime \subseteq \PSpace \subseteq \cdots$ for elementary problems, as well as with the concepts of reductions, hardness and completeness. All reductions will be assumed, unless otherwise indicated, to be many-one, log-space reductions.

%% file: overview.tex


This section presents four basic fragments of \FO{}, each extending the image of the standard translation $\cdot^{\#}$ along a different dimension. Our objective is to explain the techniques required to establish the decidability and complexity of their satisfiability problems. As a prelude, we consider a much simpler fragment for which satisfiability is decidable, and which illustrates the principal techniques employed  throughout this chapter---in particular the use of `small model' properties to establish upper complexity bounds, and of tiling problems to establish 
lower complexity bounds. As a coda, we return to the historical roots of the \textit{Entscheidungsproblem}, and
examine fragments of \FO{} defined in terms of quantifier prefixes. 

Define the \textit{monadic fragment}, \FOMon{}, to be the collection of first-order formulas over signatures of unary predicates only;  predicates of arity greater than one (other than equality) as well as function symbols, individual constants and proposition letters are prohibited. This was one
of the earliest quantificational fragments of first-order logic for which satisfiability was shown to be decidable, by L.~L\"{o}wenheim, in 1915~\cite{kpht:low15}.
Let $\phi$ be a sentence in \FOMon{}, and suppose that $\fA \models \phi$. Let 
$k \geq 1$ be the number of individual variables appearing in $\phi$, and let
the structure $\fB$ be obtained from 
$\fA$ as follows: for each 1-type $\pi$ realized in $\fA$, if there are at most $k$ elements having 1-type $\pi$ in $\fA$, do nothing; otherwise, remove all but $k$ of them. A simple structural induction shows that, for any formula $\psi(\bar{y})$ featuring at most $k$ variables, and any tuple $\bar{b}$ from $B$ of the appropriate arity, $\fA \models \psi(\bar{b})$ if and only if $\fB \models \psi(\bar{b})$. It follows in particular that $\fB \models \phi$. Since the number of 1-types is bounded by $2^{\sizeof{\phi}}$, we have $|B| \leq k \cdot 2^{\sizeof{\phi}}$. Thus, if $\phi$ has a model at all, it has a `small' model of cardinality
$2^{O(\sizeof{\phi})}$. Moreover, any such model $\fB$ (interpreting the signature of $\phi$) 
can be written down using space bounded by an exponential function of $\sizeof{\phi}$, and
it can be checked whether $\fB \models \phi$ by brute force in time bounded by an exponential function of $\sizeof{\phi}$.
Hence, $\Sat(\FOMon)$ is in \NExpTime. We remark that the prohibition on individual constants and proposition letters is inessential: they can be allowed without affecting this upper complexity bound.

To obtain a matching lower complexity bound, we introduce the notion of a tiling problem. 
A {\em tiling system} is a triple $\cT= (\cC,\cH,\cV)$, where $\cC$ is a finite
set, and $\cH$, $\cV$ binary relations over $\cC$. We call the elements
of $\cC$ {\em colours}, and $\cH$ and $\cV$ the {\em horizontal constraints} and {\em vertical constraints}, respectively.  
Writing $[1,N]$ for the set of integers $\set{1, \dots, N}$, say that a $\cT$-{\em tiling of size $N$} is a function $t: [0,N{-}1]^2 \rightarrow \cC$ such that, for all $i,j \in \N$ ($0 \leq i,j <N$):
(i) $\langle t(i,j),t(i{+}1,j) \rangle \in \cH$; and (ii) $\langle t(i,j),t(i,j{+}1) \rangle \in
\cV$, with addition understood modulo $N$. Think of the elements
of $\cC$ as colours of unit-square tiles which must be placed on an $N {\times} N$ grid with toroidal wrap-around: the pairs in $\cH$ list which colours
can go immediately to the `right' of which others; those in $\cV$ list which colours can go immediately `above' which others. 
Any tiling system $\cT$ defines the following {\em exponential-sized tiling problem}: given a word $\bar{c}$ of length $n$ over the alphabet $\cC$,  and letting $N = 2^{n}$, determine whether 
$\cT$ admits a tiling of size $N$ in which the sequence $\bar{c}$ is placed in the bottom left-hand corner (positions $\langle 0,0 \rangle \cdots \langle n{-}1, 0 \rangle$). It is known that there exist tiling systems for which
this problem is \NExpTime-complete~\cite{kpht:fuerer84}. 

To show the \NExpTime-hardness of $\Sat(\FOMon)$, it thus suffices to reduce the exponential tiling problem for an an arbitrary tiling system $\cT$ to it. Fixing $\cT= \langle C,H,V \rangle$, suppose we are given an instance $\bar{c}$ of this problem of
size $|\bar{c}| = n$, and let $N= 2^n$. We are required to compose an \FOMon-formula $\phi_{\bar{c}}$, satisfiable if and only if 
$\cT$ has tiling of size $N$ with $\bar{c}$ in the bottom left-hand corner. Our formula will feature unary predicates $X_0, \dots X_{n{-}1}$ and $Y_0, \dots Y_{n{-}1}$ to encode the digits (least significant first) of
a pair of co-ordinates $(x,y)$ in the range $[0,N{-}1]$. Consider the \FOMon-sentence
\begin{equation}
\forall x \exists y	\Big[
\bigwedge_{0 \leq i<n} \big((X_ix \leftrightarrow X_iy)  \leftrightarrow \neg \bigwedge_{0 \leq j <i} X_jx\big)\wedge
\bigwedge_{0 \leq i<n} (Y_ix \leftrightarrow Y_iy)\Big].
\label{kpht:eq:monGrid}
\end{equation}
Recalling the usual algorithm for incrementing an $n$-bit number, we can read~\eqref{kpht:eq:monGrid} as saying
that, for every (grid square) $x$, there is a (grid square) $y$ immediately to its `right'. Clearly, we can write a corresponding sentence for the vertical connections. Let the conjunction of these two sentences be $\phi_n$. It is obvious that $\phi_n$ is satisfiable, and that any of its models embeds a copy of the toroidal grid of size $N$ in the obvious sense. To complete the definition of $\phi_{\bar{c}}$, we take the colours $\cC$ to be unary predicates. 
It is straightforward to write $\Sat(\FOMon)$-formulas expressing that the elements of this grid respect the
constraints $\cH$ and $\cV$, and that the word $\bar{c}$ appears in the bottom left-hand corner. Conjoining all these formulas with $\phi_n$, we obtain the desired $\phi_{\bar{c}}$. Careful analysis shows that this construction can be carried out by a Turing machine using only logarithmic working memory, thus
completing the reduction.
(For details, see~\cite[pp.~253 ff.]{kpht:bgg97}). 
Putting together these upper and lower bound arguments:
\begin{theorem}
	The fragment \FOMon{} has the finite model property, and its satisfiability problem is $\NExpTime$-complete.
	\label{kpht:theo:mon} 
\end{theorem}


\subsection{The two-variable fragment} 
\label{kpht:sec:fo2}
With these techniques under our belt, 
let us return to the standard translation $\cdot^\#$, exemplified in~\eqref{kpht:eq:standardTrans1}--\eqref{kpht:eq:standardTrans2}.
Any formula in the image of this translation is evidently a first-order sentence over a signature of unary and binary predicates, and
featuring no logical variables other than $x$ and $y$. These characteristics suffice for the decidability of satisfiability, as we proceed to show.
Define the $k$-variable fragment of first-order logic, here denoted $\FO^k$, to be the set of function-free first-order formulas featuring at most $k$ logical variables. The case of particular interest here is $k{=}2$, where, without loss of generality, we may take the variables in question to be 
$x$ and $y$. We allow equality and individual constants in \FOt, as well as predicates of any arity (but no function-symbols). However, where satisfiability is concerned, it suffices to consider the fragment of $\FOt$ over a signature of unary and binary predicates only (still with equality), as the general case can be reduced to this sub-fragment. It is this sub-fragment, therefore, that we consider in the sequel.
 
To prove a small model property for \FOt, following~\cite{kpht:gkv97}, we first establish that we may confine attention to formulas of a simple form.
Let $\phi$ be any $\FOt$- sentence containing
a proper subformula $\theta(x)$ of the form $\exists y \, \chi(x,y)$,
with $\chi$ quantifier free. Let $P$ be a new unary predicate, $\phi'$ be the result of substituting $Px$ for some occurrence 
of $\theta$ in $\phi$, and $\psi$ the formula $\forall x \exists y (Px \rightarrow \chi) \wedge \forall x \forall y (\chi \rightarrow Px)$.
Evidently, any model $\fA \models \phi$ may be expanded to a model $\fA' \models \phi' \wedge \psi$ by setting $P^{\fA'} = \set{a \colon \fA \models \theta(a)}$; moreover, $\phi' \wedge \psi$ entails $\phi$. Thus $\phi$ and $\phi' \wedge \psi$ are satisfiable over the same domains. A similar procedure can be carried out
if $\phi$ contains
a proper subformula of the form $\forall y \, \chi(x,y)$.
By repeatedly applying this `re-writing' procedure, we obtain  a formula satisfiable over the same domains as $\phi$, which, following minor re-arrangement, has the form
$\forall {x} \forall y \, \alpha' \wedge \bigwedge_{h=1}^{m} \forall {x} \exists y \, \beta'_h$,  
with $\alpha'$ and $\beta'_1, \dots, \beta'_m$ are quantifier-free. 
%
Now, over domains of cardinality at least 2,
$\forall y \,\alpha'(x,y)$ is logically equivalent to  
$\forall y\big(x {=} y \vee (\alpha'(x,x) \wedge \alpha'[x{=}y/\bot])\big)$, where $\alpha'[x{=}y/\bot]$ is the result of replacing every occurrence of 
$x {=} y$ in $\alpha'$ by $\bot$, and similarly
$\exists y \, \beta'_h(x,y)$ is logically equivalent to  
$\exists y \big(x {\neq} y \wedge (\beta'_h(x,x) \vee \beta_h[x{=}y/\bot])\big)$. 
Thus, $\phi$ is satisfiable over the same domains of cardinality at least two as a sentence $\phi^*$ of the form
\begin{equation}
\forall x \forall y (x= y \vee \alpha) \wedge \bigwedge_{h=1}^{m} \forall {x} \exists y (\beta_h \wedge x \neq y),  
\label{kpht:eq:snf}
\end{equation}
with $\alpha$ and $\beta_1, \dots, \beta_m$ quantifier- and equality-free. 
An \FOt-formula of this form is said to be in {\em Scott normal form} (see~\cite{kpht:scott62}).
Moreover, the computation of $\phi^*$ from $\phi$ as described above 
requires only polynomial time. To obtain a small model property for \FOt, therefore, we may confine attention to 
Scott-normal-form formulas. 

Let $\phi^*$ be of the form~\eqref{kpht:eq:snf}, and suppose $\phi^*$ has a model $\fA$. 
Remembering that every element $a \in A$ has a 1-type in $\fA$, denoted $\tp^\fA[a]$, call $a$ a {\em king} if it 1-type is realized by no other element of $A$. Clearly, there are at most $2^{O(\sizeof{\phi^{*}})}$ kings.
We select, for each king $a$, and for each $h$ ($1 \leq h \leq m$), an  element $b \in A \setminus \set{a}$  such that $\fA \models \beta_h[a,b]$,
which we refer to as a `witness' for $b$. We call the set of all  witnesses thus selected, along with the kings themselves, the {\em court},
denoted $C$. Evidently, $|C|$ is also $2^{O(\sizeof{\phi^{*}})}$. Finally, define $\Pi$ to be the set of 
1-types $\pi$ realized in $\fA$  more than once (i.e.~not by kings), and
let $B$ be the set $C$ together with the set of triples $\set{\langle \pi, h, k \rangle \mid \text{$\pi \in \Pi$, $1 \leq h \leq m$, $0 \leq k <3$}}$;
thus, $|B|$ is $2^{O(\sizeof{\phi^{*}})}$.

We build a model $\fB \models \phi^{*}$ over $B$. For the elements in $C \subseteq A$, we
simply copy the relevant part of $\fA$, so that $\fB \restr C = \fA \restr C$; furthermore we
set the 1-type of any element $\langle \pi, h, k \rangle \in B \setminus C$ 
to be $\pi$. At this point, $\fB$ is completely defined on $C$, and, moreover, the 1-type of every element of $\fB$ is defined. Since $\fB \restr C = \fA \restr C$, all kings will have all their required witnesses; we need to provide witnesses for the remaining elements of $B$.
Now, if any element $a  \in C$ lacks a witness for $\exists y (\beta_h \wedge x \neq y)$, then it must have a (non-royal) witness in $\fA$, of type, say $\pi \in \Pi$. Thus
we may set $\tp^\fB[a, \langle \pi, h, 0 \rangle] = \tp^\fA[a,b]$, so that $a$ acquires such a witness in $\fB$. Clearly, we may do this for all non-royal $a \in C$ without danger of any 2-types being `defined twice'. On the other hand, if $a \in B \setminus C$, then it has the form
$\langle \pi, h, k \rangle$ with $\pi$ non-royal. So pick an element $a'$ of $\fA$ with $\tp^\fA[a'] = \pi$, and for any $h$, let $b' \in A \setminus \set{a'}$ 
satisfy $\fA \models \beta_h[a',b']$. If $b'$ is a king, then we may simply set $\tp^\fB[a,b'] = \tp^\fA[a',b']$. Otherwise, the 1-type
$\pi'= \tp^\fA[b']$ is in $\Pi$, and so we may set $\tp^\fB[a,\langle \pi', h, k{+}1 \rangle] = \tp^\fA[a',b]$ (addition taken modulo 3). In this way, every element of
$B$ is given appropriate witnesses in $\fB$; moreover, no 2-types in $\fB$ are defined twice. Finally, we complete the definition
of $\fB$ by setting any undefined type $\tp^\fB[a,b]$ to be $\tp^\fA[a',b']$, where $a'$ and $b'$ are {\em distinct} elements of $A$ such that $\tp^\fA[a']= \tp^\fB[a]$ and $\tp^\fA[b']= \tp^\fB[b]$. Since at least one of these 1-types must be non-royal, such $a'$ and $b'$ can certainly be found. A simple check shows that $\fB \models \phi^{*}$, yielding the sought-after small model property. As any such model can be guessed and checked in time bounded exponentially in $\sizeof{\phi^*}$---and hence in $\sizeof{\phi}$---we see that $\Sat(\FOt)$ is in \NExpTime.

For the matching lower bound, there is no more work to do: the encoding $\phi_{\bar{c}}$ of instances of exponential-sized bounding tiling problems sketched 
in the proof of Theorem~\ref{kpht:theo:mon} requires no more than two variables, whence \NExpTime-hardness of $\Sat(\FOt)$ follows. Thus:
\begin{theorem}
The fragment \FOt{} has the finite model property, and its satisfiability problem is \NExpTime-complete.
\label{kpht:theo:fo2}
\end{theorem}

Two variables is as far as we want go:
\begin{theorem}
The problems $\Sat(\FO^k)$ and $\FinSat(\FO^k)$ are undecidable for all $k \geq 3$.
\label{kpht:theo:fo3}
\end{theorem}

We prove the first part of this theorem by using tiling systems, as encountered above, but this time
in the context of {\em infinite} tilings. Finite satisfiability can be treated similarly, by use of toroidal/periodic tilings (see, e.g., \cite[pp.~87 ff.]{kpht:bgg97}). 
Let $\cT = (\cC,\cH,\cV)$, be a tiling system.  
Writing $\N$ for the set of non-negative integers, an \textit{infinite} $\cT$-{\em tiling} is a function $t: \N^2 \rightarrow \cC$ such that, for all $i,j \in \N$:
(i) $\langle t(i,j),t(i+1,j) \rangle \in \cH$; and (ii) $\langle t(i,j),t(i,j+1) \rangle \in
\cV$. Any tiling system thus defines an {\em infinite tiling problem}: given a word $\bar{c}$ over the alphabet $\cC$, determine whether 
the system $\cT$ admits an infinite tiling in which the sequence $\bar{c}$ is placed in the bottom left-hand corner (positions $\langle 0,0 \rangle \cdots \langle |\bar{c}|{-}1, 0 \rangle$). There exist tiling systems
$\cT$ for which this problem is undecidable~\cite{kpht:wang62}. 

To prove the undecidability of $\Sat(\FO^k)$
it thus suffices to reduce the infinite tiling problem for an arbitrary tiling system $\cT$ to it. Fixing $\cT= \langle \cC,\cH,\cV \rangle$, suppose we are given an instance $\bar{c}$ of this problem. We are required to compose an $\FO^k$-formula $\phi_{\cT,\bar{c}}$ satisfiable if and only if $\cT$ has an infinite tiling with $\bar{c}$ in the bottom left-hand corner.
For simplicity, we consider the case $k=4$; strengthening to $k=3$ is left as an easy exercise to the reader. Let $\fG$ be
the structure with domain $\N^2$ interpreting binary predicates $H$ and $V$ as $H^\fG = \set{\langle(i,j),(i{+}1,j)\rangle \mid i, j \in \N}$,
$V^\fG = \set{\langle(i,j),(i,j{+}1)\rangle \mid i, j \in \N}$ (see the left part of Fig.~\ref{fig:grid-like-two-transitive} in Sec.~\ref{sec:semanticConstraints}). We write an $\FO^4$-sentence $\gamma$ such that $\fG \models \gamma$ and, if $\fA \models \gamma$,
then $\fA$ contains a homomorphic image of $\fG$. It suffices to take $\gamma$ to be
$\forall x (\exists y  Hxy \wedge \exists y Vxy) \wedge \forall x y z w (Hxy \wedge Vxz \wedge Vyw \rightarrow Hzw)$.
Completing the reduction from $\cT$ is now easy. 
Let $\phi_{\cT}$ be the conjunction of the formula
\smash{$\forall x \bigvee_{C\in \cC} Cx \wedge \bigvee_{C\neq D} (Cx \wedge Dx)$} that
`says' that every grid position $x$ is assigned a unique colour from $\cC$, the formula
$\forall xy (Hxy \rightarrow \bigvee \set{Cx \wedge Dy \mid (C,D) \in \cH})$ ensuring that the horizontal constraints $\cH$ are respected, and a similar formula for the vertical constraints $\cV$. Finally, it is simple to write a satisfiable \FOt{} formula $\phi_{\bar{c}}$ ensuring that there is a horizontal sequence of elements coloured with the sequence $\bar{c}$. The
resulting $\FO^4$ sentence $\phi_{\cT, \bar{c}}=\gamma \wedge \phi_{\cT} \wedge \phi_{\bar{c}}$ is then satisfiable if and only if $\bar{c}$ is a positive instance of $\cT$, as required.

\medskip
We mention at this point a generalization of \FOt{} called the \emph{uniform one-dimensional fragment}, \UFOne{}, proposed by L.~Hella and A.~Kuusisto \cite{kpht:hk14}. In this fragment, quantification is restricted to blocks of existential (universal) quantifiers that leave at most
one variable free (\emph{one-dimensionality}) and, roughly speaking, a Boolean combination of a set of atoms is allowed only if all the atoms in this set that use
more than one variable use precisely the same set of variables (\emph{uniformity}). 
The fragment \UFOne{} can be shown to have an exponential-sized model property, whence $\Sat(\UFOne)$ is \NExpTime-complete, using similar reasoning to that used in the proof of Theorem~\ref{kpht:theo:fo2} above~\cite{kpht:kk14}. (However, 
imposing one-dimensionality alone, or uniformity alone, results in a fragment undecidable for satisfiability~\cite{kpht:hk14}.) In this sense, \UFOne{} could be said to  
capture the spirit of \FOt{}. Moreover, just as \FOt{} includes the standard translation of (Boolean, multi-) modal logic, \UFOne{} includes the translation from  polyadic (Boolean, multi-) modal logic; thus, for example, the polyadic modal  formula $\langle R \rangle(P_1, \ldots, P_k)$ translates to the \UFOne{}-formula
$\exists x_1, \ldots, x_k (Rx_0 x_1 \cdots x_k \wedge \bigwedge_{i=1}^{k} P_ix_i)$.

\subsection{The guarded fragment}
\label{kpht:sec:guarded}

Let us take a fresh look at the standard translation $\cdot^{\#}$ from propositional modal logic given in Sec.~\ref{sec:intro}.
The patterns of quantification $\forall y (Rxy \rightarrow (\phi^\#)^*)$ and $\exists y (Rx,y \wedge (\phi^\#)^*)$ occurring
in the translations of $\Box \phi$ and $\Diamond \phi$
invite generalization. We call a first-order formula {\em guarded} if all universal quantification has 
the form $\forall \bar{x} (G \rightarrow \psi)$, where $G$ is an atomic formula featuring all the free variables of $\psi$, and 
similarly, all existential quantification has the form $\exists \bar{x} (G \wedge \psi)$
with the same conditions on $G$ and $\psi$. More precisely, define the {\em guarded fragment} of first-order logic, $\GF$, to be the smallest
set of function-free first-order formulas satisfying the following conditions:
(i) $\GF$ contains all atomic formulas; (ii) $\GF$ is closed under Boolean combinations;
and (iii) if $\psi$ is in $\GF$ and $G$ is an atomic formula (possibly involving equality) such that 
$\vars(G) \supseteq \vars(\psi)$ and $\bar{x}$ a non-empty tuple of variables such that $\vars(G) \supseteq \bar{x}$, then
$\forall \bar{x} (G \rightarrow \psi)$ and $\exists \bar{x} (G \wedge \psi)$ are in $\GF$.
For $k > 1$, we define the \textit{$k$-variable guarded fragment}, denoted $\GFk$, to be the subset of $\GF$
involving at most $k$ logical variables. 
Thus, $\GFk = \GF \cap \FOk$, for all $k$.  
The fragment \GF{} was first identified by H. Andr{\'e}ka, J. van Benthem and I. N\'{e}meti~\cite{kpht:avbn98}, who showed decidability of satisfiability. Individual constants and equality are allowed in \GF. For simplicity, however, in the presentation here we shall ignore individual constants, but allow equality. 

We say that a \GF-formula $\phi$ is in {\em normal form} if it has the shape
\begin{equation}
	\bigwedge_{h=1}^{\ell} 
	\forall \bar{x}_h \big(A_h(\bar{x}_h) \rightarrow \exists \bar{y}_h \, \chi_h(\bar{x}_h,\bar{y}_h)\big)  \wedge
	\bigwedge_{h=1}^{m} \forall \bar{z}_h \big(C_h(\bar{z}_h) \rightarrow \omega_h(\bar{z}_h)\big),
\label{kpht:eq:normalFormGFk}
\end{equation}
where:
\textup{(i)} $\ell$ and $m$ are non-negative integers;
\textup{(ii)} the $\bar{x}_h$, $\bar{y}_h$ and $\bar{z}_h$ are non-empty tuples of variables; 
\textup{(iii)} the $A_h(\bar{x}_h)$ and $C_h(\bar{z}_h)$ are atoms (possibly equality atoms) with the indicated variables; and \textup{(iv)} the $\chi_h(\bar{x}_h, \bar{y}_h)$ and the  $\omega_h(\bar{z}_h)$ are quantifier-free formulas with the indicated variables.
We refer to the conjuncts $\forall \bar{x}_h (A_h(\bar{x}_h) \rightarrow  \exists \bar{y}_h \, \chi_h(\bar{x}_h,\bar{y}_h))$
as the \textit{witness requirements} of $\phi$, and to the conjuncts $\forall \bar{z}_h (C_h(\bar{z}_h) \rightarrow \omega_h(\bar{z}_h))$ as the \textit{universal constraints} of $\phi$. Using essentially the same argument as for \FOt, it can be shown that any sentence in \GF{} can be re-written, in polynomial time, as a normal-form formula satisfiable over the same domains. Thus, from the perspective of determining (finite) satisfiability, we may restrict attention to normal-form formulas.

The fragment $\GF$ has an appealing decision procedure. Let $\phi$ be as in~\eqref{kpht:eq:normalFormGFk}. 
Say that a $k$-type $\sigma$ is {\em guarded} if either $k=1$, or $\sigma$ contains a positive literal $P\bar{x}$, where $\bar{x}$ is a tuple featuring all the variables $x_1, \dots, x_k$.
It helps to think of $\sigma$ as a small structure over the domain of elements $\set{x_1, \dots, x_k}$. Now suppose $\sigma$ and $\tau$ are guarded types (thought of as structures),    
and suppose $\rho: \sigma \hookrightarrow \tau$ is a partial isomorphism.  
We denote the domain and image of $\rho$ by $\mathrm{dom}(\rho)$ and $\mathrm{im}(\rho)$, respectively; thus $\rho$ maps $\mathrm{dom}(\rho)$ bijectively to $\mathrm{im}(\rho)$. 

Let 
$\sigma$ be a guarded type over the signature of $\phi$, and
suppose $\bar{w}$ is a tuple chosen from the variables of $\sigma$ (repeats allowed) such that $\sigma \models A_h(\bar{w})$. Recall that 
$A_h(\bar{x}_h)$ is the antecedent of one of the witness requirements of $\phi$ given in~\eqref{kpht:eq:normalFormGFk}. 
We say that a type $\tau$ is an $h$-\textit{witness for} $\bar{w}$ {\em in} $\sigma$ if there is a partial isomorphism
$\rho$ from $\sigma$ to $\tau$ such that the set of variables occurring in $\bar{w}$ is exactly $\mathrm{dom}(\rho)$, and
$\tau \models \chi_h(\rho({\bar{w}}),\bar{v}')$ for some tuple $\bar{v}'$ of variables of $\tau$.
As a guide to intuition, suppose $\fA \models \phi$. If the type $\sigma$ is realized in $\fA$ by some tuple
$\bar{a}$ of distinct elements, and $\bar{w}$ is as just described,
there exists some tuple $\bar{a}'$ chosen from $\bar{a}$ such that
$\fA \models A_h(\bar{a}')$. And since $\fA \models \phi$,
there exists some tuple of elements $\bar{b}$ such that
$\fA \models \chi_h(\bar{a}',\bar{b})$.  
Taking $\tau_h$ to be the type of the elements of $\bar{a}',\bar{b}$ (in some order), we see that $\tau_h$ is an $h$-{witness for} $\bar{w}$ {\em in} $\sigma$, and is realized in $\fA$. Thus, if 
$\sigma$ is a guarded type realized in $\fA$, then, for every $h$
($1 \leq h \leq \ell$), $\sigma$ has an $h$-witness $\tau_h$ also realized in $\fA$.

We can now explain the decision procedure for \GF. Let $\phi$ be given, as in~\eqref{kpht:eq:normalFormGFk}, and
let $T$ be the set of all guarded types $\tau$ over the signature of $\phi$ that satisfy the universal constraints of $\phi$. Evidently, $T$ is finite.
Call any $\sigma \in T$ {\em bad} if,  for some tuple $\bar{w}$ chosen from $\vars(\sigma)$,
and for some $h$ ($1 \leq h \leq \ell$), $\sigma \models A_h[\bar{w}]$,
but $T$ contains no $h$-witness for $\bar{w}$ in $\sigma$. Now consider each 
$\sigma \in T$ in turn, and remove all bad ones. (This might cause some previously good guarded types to become bad.) Repeat until $T$ contains no
bad guarded types. If, at the end of this process, $T$ is non-empty, then output ``satisfiable''; otherwise, output ``unsatisfiable''.

That the above procedure always terminates follows immediately from the finiteness of $T$.
Furthermore, we also see that, if $\fA \models \phi$, then it outputs ``satisfiable'', since, no guarded type realized in $\fA$ can ever be removed from
$T$, and $T$ cannot be empty to start with (in particular, it must contain all 1-types realized in $\fA$). Conversely, if the procedure outputs ``satisfiable'', it is straightforward
to build a `tree-like' model $\fA \models \phi$, as we now explain. Select any guarded type $\sigma$ from the set $T$ obtained at the 
end of the procedure;
remember that we may think of this guarded type as a small structure. Start by taking 
$\fA$ to be a copy of $\sigma$. (We will add more elements as we proceed.) 
Now consider any 
tuple $\bar{a}$ of elements of $\fA$ and any $h$ ($1 \leq h \leq \ell$). If $\bar{a}$ satisfies $A_h$ in $\fA$, then the elements of $\bar{a}$ occur in a single
copy of some $\sigma \in T$, and by construction of $T$, there exists 
a suitable $h$-witness $\tau \in T$ and an associated partial isomorphism $\rho$ such that $\rho: \sigma \hookrightarrow \tau$. 
Accordingly, we
add a fresh copy of $\tau$ to $\fA$, identifying the elements in $\mathrm{im}(\rho)$ with those in $\mathrm{dom}(\rho)$ as specified by $\rho$.
In this way, we ensure that 
the $h$th witness requirement is satisfied in respect of the tuple $\bar{a}$. By repeating this process indefinitely, we ensure that, however the resulting structure $\fA$ is 
completed, all the witness requirements are satisfied for every tuple. Finally, to complete the definition of $\fA$, we declare that all tuples 
whose type has not yet been fully defined
shall satisfy no further predicates. Since the universal constraints of $\phi$ are guarded, and since they hold by definition for all the copies of the
elements in $T$, we have $\fA \models \phi$.

The cardinality of $T$ is bounded by $2^{|\Sigma|\cdot k^k}$, where $\Sigma$ is the signature of $\phi$, and $k$---the number of variables in $\phi$. 
By careful analysis of the amount of data required to specify the types in $T$,
the above procedure can be shown to run in time doubly exponential in $\sizeof{\phi}$, falling to singly exponential if we bound the number of variables by some fixed $k$. Matching lower bounds were first obtained by E.~Gr\"{a}del~\cite{kpht:gra99}, and can be obtained by encoding runs of exponential-space-bounded  alternating Turing machines (polynomial-space-bounded 
if the number of variables is bounded). 
\begin{theorem}
$\Sat(\GF{})$ is \TwoExpTime-complete; $\Sat(\GFk{})$ is \ExpTime-complete for $k \geq 2$.
\label{kpht:theo:gf}	
\end{theorem}
 
The structure $\fA$ constructed following a successful run on $T$ as just described is {\em tree-like}, i.e.~it admits a {\em tree decomposition} of bounded tree-width. A {\em tree decomposition} of a structure $\fA$ is a tree, each of whose nodes is labelled with a finite set of elements  
from $A$ (usually called a {\em bag}), satisfying the conditions: (i) for every tuple $a_1,\ldots,a_r$ such that $\fA\models \alpha(a_1,\ldots,a_r)$ with $\alpha$ atomic, there exists a bag $V$ such that $\{a_1,\ldots,a_r\}\subseteq V$; and (ii)
for each
$a \in A$, the set of nodes whose bags contain $a$
is connected (i.e.~forms a sub-tree). Note that (i) implies that every $a\in A$ is contained in some bag (as it trivially satisfies $a=a$).  The decomposition has {\em tree-width} 
$w{-}1$ if the number of elements represented in each bag is at most $w$. Indeed, taking the copies of the guarded types used in the construction of \fA{} as the bags of its tree-composition,  we get a {\em tree decomposition} of \fA{} of tree-width bounded by the maximal arity of the predicates in the signature. 
 
More obviously perhaps, we can expect $\fA$ to be infinite. However, it can be shown that \GF{} has the finite model property. The first proof was given by E.~Gr\"{a}del~\cite{kpht:gra99}, using B.~Herwig's~\cite{kpht:herwig93}
extension of a deep combinatorial result due to E.~Hrushovski~\cite{kpht:hrushovski91}. 
An elementary (and more general) construction was given by V.~B\'{a}rany, G.~Gottlob and M.~Otto~\cite{kpht:bgo14}. 
Here we present yet another, surprisingly simple proof employing a probabilistic argument. This proof is due to O.~Fiuk \cite{kpht:fiu26}
and it revives Y.~Gurevich and S.~Shelah's ideas used for the G\"odel fragment~\cite{kpht:gs83}.

Fix a satisfiable \GF{} sentence $\phi$ in normal form as in (\ref{kpht:eq:normalFormGFk}). Without loss of generality, 
we may assume that the tuples of variables $\bar{y}_h$ are actually singletons $y_h$  (see~\cite{kpht:st04}). Let 
$T$ be the set of guarded types obtained by the decision procedure described above, and let $X=|T|+1$. (If $\phi$ is satisfiable, then 
$T$ is non-empty.) Let $W$ be the maximal arity of a predicate in $\phi$. Now let $T_1$ be the set of all $1$-types from $T$ and for $k=2, \ldots, W$, let $T_k$ be the set consisting of all guarded $k$-types from $T$ and the additional auxiliary element $\bot$.


Let $n \in \N$. We construct a random structure $\fB$ as follows.
Initially, let $\fB$ be the structure over the domain $\{0, \ldots, n-1\}$ with all relations empty.
Repeat for $k=1, \ldots, W$: for every tuple $\bar{b}=b_1, \ldots, b_{k}$, $b_1< b_2 \ldots <b_k$, of elements of $B$, randomly choose an element $\sigma$ from $T_k$. 
If $\sigma$ is a type (that is $\sigma \not= \bot$), and agrees with the current $\type{\fB}{\bar{b}}$ on all tuples containing at most $k{-}1$ variables then
set $\type{\fB}{\bar{b}}:=\sigma$ (observe that this step defines the types of all permutations of $\bar{b}$ and all of them belong to $T_k$); 
otherwise (in particular, when $\sigma=\bot$) leave $\type{\fB}{\bar{b}}$ untouched
(note that, in this case,  $\type{\fB}{\bar{b}}$ contains negations of all atoms using all the variables $x_1, \ldots, x_k$, and hence is unguarded).

Now we show that for sufficiently large $n$ the probability 
that $\fB \models \phi$ is positive. 
As already shown there is a (possibly infinite) model $\fA \models \phi$ realizing \emph{only} guarded types from $T$.
If we use the same construction, but start it not from a copy of single type from $T$ but rather from the disjoint union 
of copies of all types in $T$ we will get a model $\fA' \models \phi$ realizing \emph{all} types from $T$ (and no other guarded types).
The structure $\fA'$ will play an auxiliary role in our analysis.
First, note that all the guarded types realized in $\fB$ are in $T$, whence the universal constraints of $\phi$ are all
respected.
It remains to consider the witness requirements
$\forall \bar{x}_h \big(A_h(\bar{x}_h) \rightarrow \exists {y}_h \, \chi_h(\bar{x}_h, {y}_h)\big)$.

For $h=1, \ldots, \ell$, we say that a tuple $\bar{b}$ of elements of $\fB$ (repeats allowed) is $h$-\emph{safe}
if either    
    (i) the length of $\bar{b}$ does not match the arity of $A_h$, 
	  (ii) $\fB \not\models A_h(\bar{b})$, or
		(iii) for some $b \in \bar{b}$, we have $\fB \models \chi_h(\bar{b}, b)$.
If $\bar{b}$ is not $h$-safe then we say that it has an $h$-th \emph{witness} if 
for some  $b \not\in \bar{b}$ we have $\fB \models \chi_h(\bar{b}, b)$.
We denote by $\NONSAFE{\bar{b}, h}$ the event ``$\bar{b}$ is not $h$-safe''
and by $\NOWITNESS{\bar{b}, h}$ its subevent ``$\bar{b}$ is not $h$-safe and does not
have an $h$-th witness''. 
Now, the event ``$\fB \not\models \phi$'' is the union of all events $\NOWITNESS{\bar{b}, h}$,
for tuples $\bar{b}$ of size at most $W$ and $1 \le h \le \ell$. 
Using the union bound we estimate:
~
\begin{align} \label{eq:est1}
\Prob[\fB \not\models \phi]=\Prob[\bigcup_{\bar{b}, h} \NOWITNESS{\bar{b}, h}] \le \sum_{\bar{b}, h} \Prob[\NOWITNESS{\bar{b}, h}]=*
\end{align}
~
We now estimate the probability that a single non-$h$-safe tuple lacks an $h$-th witness.
\begin{claim} \label{c:est}
\begin{enumerate}[(i)] 
\item If $\bar{b}$ is non-$h$-safe, $b \not\in \bar{b}$, then $\Prob[b \text{ is an $h$-th witness for }\bar{b}] \ge  1/X^{2^W}$.
\item $\Prob[\NOWITNESS{\bar{b}, h} | \NONSAFE{\bar{b}, h}] \le (1 - 1/X^{2^W})^{n - W}$
\end{enumerate}
\end{claim}		 
\begin{proof}
If $\bar{b}$ is non-$h$-safe then $\fB \models A_h(\bar{b})$. Let $\bar{b}'$ be the tuple of all distinct elements of 
$\bar{b}$. As $\type{\fB}{\bar{b}'}$ is guarded (by $A_h$) it is realized in $\fA'$ by some tuple $\bar{a}'$.
Let $\rho:\bar{b}' \rightarrow \bar{a}'$ be the corresponding isomorphism.
Then $\fA' \models A_h(\rho(\bar{b}))$. 
As $\fA' \models \phi$,
there exists $a \not\in \rho(\bar{b})$ such that $\fA' \models \chi_h(\rho(\bar{b}), a)$. Extend $\rho$ by setting $\rho(b):=a$.
Clearly,
$\Prob[b \text{ is an  $h$th witness for } \bar{b}] \ge \Prob[\type{\fB}{\bar{b}'b}=\type{\fA'}{\rho(\bar{b}'b)}$]. 
As $\type{\fB}{\bar{b}'}=\type{\fA'}{\rho(\bar{b}')}$ the latter event holds if $\type{\fB}{\bar{b}^*}=\type{\fA'}{\rho(\bar{b}^*)}$ for every tuple $\bar{b}^*$ 
built of elements of $\bar{b}'b$ in increasing order, 
containing $b$. For this to happen it suffices that in the process of building $\fB$, 
for each such ${\bar{b}^*}$ we chose $\type{\fA'}{\rho(\bar{b}^*)}$ if the latter is guarded and $\bot$ otherwise.
Those random choices for different tuples $\bar{b}^*$ are mutually independent. The chance that  a single such choice is as required is $1/X$,
and the number of the relevant tuples is a most $2^W$. This justifies part (i).  For part (ii) note that
 for $b, b' \not\in \bar{b}$, $b \not= b'$, the events 
``$b$ is an $h$-th witness for $\bar{b}$'' and 
``$b'$ is an $h$-th witness for $\bar{b}$'' are independent, as the first depends on the choices of the types of some tuples containing $b$ but not containing $b'$ 
and the second---vice versa.
Taking this into account and noting that there are at least $n-W$ possible choices of $b$ (as $|\bar{b}| \le W$)  in part (i) we get part (ii). 
\end{proof}

Using the fact that $\NOWITNESS{\bar{b}, h}$ is a subevent of $\NONSAFE{\bar{b}, h}$, and then part (ii) of Claim \ref{c:est} we continue
the estimations from (\ref{eq:est1}) and get:
\begin{align}
* \le \sum_{\bar{b}, h} \Prob[\NOWITNESS{\bar{b}, h} | \NONSAFE{\bar{b}, h}] \le n^{W} \cdot \ell \cdot (1 - X^{-2^W})^{n - W}
\end{align}

Noting that the values of $W, \ell$ and $X$ depend only on $\phi$ and hence may be treated as constants, we see that the last estimation
approaches $0$ as $n$ approaches infinity, and hence, for sufficiently large $n$, $\fB \models \phi$ with strictly positive probability.
With more careful calculations it can be shown that this happens already for doubly exponentially large $n$; this gives an optimal
upper bound on the size of minimal models, obtained earlier by a much more complicated construction in \cite{kpht:bgo14}.

\begin{theorem}
\GF{} has the finite model property.
\end{theorem}

%

\medskip
We mention finally that there are extensions of \GF{} in which the notion of guard is relaxed. In the \emph{packed-guarded fragment} 
proposed by M.~Marx \cite{kpht:mar01} a guard $G$ in $\forall \bar{x} (G \rightarrow \psi)$ or $\exists \bar{x} (G \wedge \psi)$ need not be an atomic formula, 
but may be a conjunction $G=G_1 \wedge \ldots \wedge G_k$, where each $G_i$ is an atom or existentially quantified atomic formula, and
any pair of free variables of $G$ appears together as free variables in one of the $G_i$ (as previously, the free variables of $\psi$ must also appear in $G$).
The packed guarded fragment is equivalent to the \emph{clique-guarded fragment} proposed by E.~Gr\"adel \cite{kpht:gra99b}; the slightly weaker \emph{loosely guarded fragment} was proposed earlier by J.~van Benthem \cite{kpht:ben97}.
All these logics retain the finite model property \cite{kpht:hodkinson02} and have \TwoExpTime{} satisfiability \cite{kpht:gra99, kpht:gra99b}.

\subsection{The unary negation fragment}
\label{kpht:sec:unf} 
We return again to
the standard translation $\#$ from
modal logic from Sec~\ref{sec:intro}. Writing $(\Box \phi)^\#$ not as $\forall y \big(Rxy \rightarrow (\phi^\#)^*\big)$ but rather, in
the logically equivalent form $\neg \exists y \big(Rxy \wedge \neg(\phi^\#)^*\big)$, we observe that any formula in the image of the translation has the 
property that negation occurs only in front of subformulas with at most one free variable. This characteristic too suffices for decidability of satisfiability.
The \emph{unary negation fragment}, \UNFO{}, defined by B.~ten Cate and L.~Segoufin \cite{kpht:stc13}, is the least set of formulas satisfying the following conditions: (i) it contains all atomic formulas;
(ii) it is closed under conjunction and disjunction; (iii) it is closed under existential quantifications; and (iv) if $\phi$ is a \UNFO{} formula with at most one free variable, 
then also $\neg \phi$ is in \UNFO{}. Individual constants and equality are permitted. Note that \UNFO{} is not closed under arbitrary negations, and in particular does not allow inequalities. (Their addition actually leads to undecidability.) 
Technically,  \UNFO{} does not feature the symbol $\forall$; informally, however, we allow ourselves to use $\forall \bar{x} \neg \phi$ as a notational variant for $\neg \exists \bar{x}  \phi$. 
Under this convention,  $\forall xy \neg R(x,y)$ is in \UNFO{} but  $\forall xy\,   R(x,y)$ is not.



The fragment \UNFO{} can naturally express some important concepts from database theory and knowledge representation: \emph{conjunctive queries} (sentences of the form $\exists \bar{x} \psi$, where  $\psi$ is a conjunction of  atoms), any Boolean combinations of conjunctive queries, and \emph{frontier-one tuple generating dependencies}
(sentences of the form $\forall \bar{x} y (\psi(\bar{x}, {y}) \rightarrow \exists \bar{z} \, \psi'({y}, \bar{z})   )$, where $\psi$ and $\psi'$ are  conjunctions of atoms).

Decidability of satisfiability for \UNFO{} was shown in \cite{kpht:stc13} by reduction to modal logic.
Here we sketch an alternative, direct proof. For simplicity, assume that constants are not present. Using a procedure similar to that used for \FOt{}, we translate \UNFO{} formulas to the following normal form:
\begin{eqnarray}
\forall \bar{x} \neg \omega(\bar{x}) \wedge \forall x \exists \bar{y} \, \chi(x,\bar{y}),
\label{eq:nf}
\end{eqnarray}
where $\omega$ and $\chi$ are quantifier-free \UNFO{}  formulas in negation normal form.
Given a structure $\fA$, 
$\phi$ as in (\ref{eq:nf}) and 
$a, \bar{b}$ in $A$ such that
$\fA \models \chi(a,\bar{b})$ we call
$\fA \restr \{a, \bar{b} \}$ a \emph{witness structure} for $a$.

A structure $\fA$ is $d$-tree if its domain $A$ can be arranged as a rooted tree in which every node $a \in A$ has at most $d$ children (denoted $ch(a)$), and all relations  are local: if $\fA \models R(\bar{a})$ then $\bar{a} \subseteq \{a\} \cup ch(a)$, for some $a \in A$.
For a $d$-tree structure $\fA$, $a \in A$ and $k \in \N$, we denote by $tree(a)$ the set of nodes in the subtree of $a$, and by $tree_k(a)$ the set  of  nodes of $tree(a)$
 at distance at most $k$ from $a$. Note that a $d$-tree structure admits a tree decomposition of width $d$, by taking as bags the sets $\{a\}\cup ch(a)$ for each $a\in \fA$ .

Let us see that every satisfiable normal-form \UNFO{} sentence $\phi$ has a $|\bar{y}|$-tree model. We construct such a model by `unravelling' an arbitrary model $\fA \models \phi$ into $\fA'$.
During this process we incrementally maintain a pattern function  $\fh:A' \rightarrow A$. First, pick any $a \in A$ and set a fresh copy $a'$ as the root of $A'$;
define $\type{\fA'}{a'}=\type{\fA}{a}$ and $\fh(a')=a$. Then proceed in a loop in a depth-first manner, as follows. Take a leaf $a'$ in the current $\fA'$ and select
a  witness structure $\fA \restr \{\fh(a'), a_1, \ldots, a_s\}$ for $\fh(a')$ in $\fA$. Add fresh copies $a_j'$ of every $a_j$ to $A'$; set $\fh(a_j')=a_j$, and make 
$\fA' \restr \{a', a_1', \ldots, a_s' \}$  isomorphic to $\fA \restr \{\fh(a'), a_1, \ldots, a_s\}$. If necessary, repeat ad infinitum. This yields 
a structure $\fA'$ that
is indeed a model of $\phi$: (i) $\fA' \models \forall x \exists \bar{y} \chi(x,\bar{y})$ holds, since  witness structures are explicitly added at each step;
(ii) $\forall \bar{x} \neg \omega(\bar{x})$ holds, since if violated by a tuple $\bar{a}'$, it would be also violated  by
$\fh(\bar{a}')$ in $\fA$; the latter is implied by a straightforward observation that 
$\fh$ is a $1$-type-preserving homomorphism and the fact that  only unary atoms may occur negated in $\omega$.
Clearly, $\fA'$ is a $|\bar{y}|$-tree.

Next, let us rewrite $\omega$ (with an exponential blowup) into disjunctive normal form: $\omega(\bar{x})=\omega_1(\bar{x}_1) \vee \ldots \vee \omega_k(\bar{x}_k)$ (with $\bar{x}_i \subseteq \bar{x}$, for $i=1, \ldots,k$). Then $\forall \bar{x}  \neg \omega(\bar{x}) \equiv \forall \bar{x}_1 \neg \omega_1(\bar{x}_1) \wedge \ldots \wedge  \forall \bar{x}_k \neg \omega_k(\bar{x}_k)$. 
Assume for a moment that all the $\omega_i$ are \emph{connected}---meaning that for every $i$, any pair of variables in $\bar{x}_i$ occurs together in a some atom of $\omega_i$. Under this assumption 
we decide the satisfiability of $\phi$, via a type-elimination algorithm, similar in style to the one
used for \GF{}  in Sec.~\ref{kpht:sec:guarded}.

A $\phi$-\emph{tree-type} is a $|\bar{y}|$-tree-like structure over the signature of $\phi$ with all leaves at depth $|\bar{x}|$, 
defined over a standard domain (root $\varepsilon$, children  $v0, v1, \ldots$ of any $v$).
We say that a $\phi$-tree-type $\fC$ is  \emph{adequate}  if $\fC \models \forall \bar{x} \neg \omega(\bar{x}) \; (\equiv \forall \bar{x}_1 \neg \omega_1(\bar{x}_1) \wedge \ldots \wedge  \forall \bar{x}_k \neg \omega_k(\bar{x}_k))$, and for every non-leaf $v \in C$ the structure $\fC \restr \{v\} \cup ch(v)$
is a witness structure for $v$.
Let $T$ be the set of all adequate $\phi$-tree-types. We say that a tree-type $\fC$ in $T$ is \emph{bad} if there is a child 
$v \in ch(\varepsilon)$ of the root of $\fC$
 such that for every  $\fC' \in T$, the subtree $\fC \restr tree(v)$ is not isomorphic to  $\fC' \restr tree_{|\bar{x}|-1}(\varepsilon)$. 
Intuitively, a non-bad type can be extended downward by one additional layer. 
We repeatedly filter $T$, eliminating bad tree-types
one by one (again, as in the case of \GF{}, removing a bad tree-type can make some other tree-types bad). If we end up with a non-empty set $T$ then we output ``satisfiable'', otherwise   ``unsatisfiable''. 

Since the number of possible $\phi$-tree-types is finite, the algorithm terminates. Let us see that its answer is correct. 
If $\phi$ is satisfiable then it admits  a $\vert{}\bar{y}\vert{}$-tree-like model $\fA$, as given above. 
The set $T_\fA$ of tree-types realized in $\fA$ (i.e., isomorphic to $\fA \restr tree_{\vert{}\bar{x}\vert{}}(a)$ for $a \in A$) consists entirely of adequate tree-types and will never be eliminated during filtering (as each of them can be extended, using $\fA$ as a pattern). Thus, the algorithm returns ``satisfiable''. 
In the opposite direction, if we finish the filtration process with a non-empty $T$ we can build an infinite tree-like model $\fA \models \phi$ 
 by piecing together tree-types from $T$ layer by layer.
The witness requirements are satisfied for every $a\in A$ within its witness structure $\fA \restr \{a, ch(a) \}$.
Since every $\omega_i$ is connected, any tuple $\bar{a}$ satisfying $\omega_i$ would have to fit entirely inside some subtree of height $\vert{}\bar{x}\vert{}$, contradicting the adequacy of the tree-types in $T$.


Recall that the above algorithm assumes that the $\omega_i$ are connected.  To make it work in the general case we need one more step. Consider a single 
$\omega_i(\bar{x}_i)$. If it is not connected, partition $\bar{x}_i$ into maximal connected components $\bar{z}_1, \ldots, \bar{z}_t$. Then 
$\forall \bar{x}_i \neg \omega_i(\bar{x}_i) \equiv \forall \bar{x}_i \neg (\gamma_1(\bar{z}_1) \wedge \ldots \wedge \gamma_t(\bar{z}_t))
\equiv \forall \bar{x}_i (\neg \gamma_1(\bar{z}_1) \vee \ldots \vee \neg \gamma_t(\bar{z}_t))$.
As the $\bar{z}_j$ are pairwise disjoint, we can distribute  $\forall$  over $\vee$, obtaining equivalently
$(\forall \bar{z}_1 \neg \gamma_1(\bar{z}_1)) \vee \ldots \vee (\forall \bar{z}_t \neg \gamma_t(\bar{z}_t))$.
Now, to solve satisfiability of arbitrary $\phi$ we non-deterministically guess for each $\omega_i$, which disjunt $\forall \bar{z}_j \neg \gamma_j(\bar{z}_j)$ holds 
and discard the rest. This reduces the problem to the one with connected $\omega_i$ solved above.

Analysing the size and the number of the $\phi$-tree-types  we can see that the algorithm  runs in doubly exponential time. A matching lower bound is obtained in  \cite{kpht:stc13}.
Interestingly, this lower bound holds for \UNFO{} with just three variables and signatures consisting only of unary and binary relation symbols (recall that for fixed $k$, \GFk{} is \ExpTime-complete).

By taking a  number of copies of the tree-types from the set $T$, a \textit{finite} model of $\phi$ can be generated, of size bounded doubly-exponentially in $\sizeof{\phi}$, thus establishing that \UNFO{} has the finite model property. (We omit this details here.) In~\cite{kpht:stc13}, this result is derived from 
the finite model property for basic modal logic.

\begin{theorem}
\UNFO{} has the finite model property. The satisfiability problem for \UNFO{} is \TwoExpTime-complete. Moreover satisfiability
is \TwoExpTime-hard already for \UNFO$^3$.
\label{kpht:theo:unfo}	
\end{theorem}

%
%

\subsection{The fluted fragment}
\label{kpht:sec:ordered}
We return yet again to  the standard translation $\#$ from propositional modal logic defined in Sec~\ref{sec:intro}. 
By renaming the variables in this translation, we obtain another fragment of \FO{} for which satisfiability is decidable. Specifically, we re-define the map $\#$ as follows:
\begin{align*}
	& p^\#  \coloneqq Px_1 \qquad & & \text{$p$ a proposition letter} \\
	& (\phi \wedge \psi)^\# \coloneqq \phi^\# \wedge \psi^\# \qquad & &\text{similarly for $\vee$, $\neg$, etc.}\\
	& (\Box \phi)^\# \coloneqq \forall x_2 (Rx_1x_2 \rightarrow (\phi^\#)^+) & \ \\
	& (\Diamond \phi)^\# \coloneqq \exists x_2 (Rx_1x_2 \wedge (\phi^\#)^+), \qquad & \ 
\end{align*}
where $\psi^+$ denotes the result of adding 1 to the indices of all variables occurring anywhere in $\psi$.
Thus, for example:
\begin{align}
& ( p \wedge \Diamond \neg p)^\# = Px_1  \wedge \exists x_2 (Rx_1x_2 \wedge \neg Px_2\big)
\label{kpht:eq:fltrans1}\\
& (q \vee  \Box(p \wedge \Diamond \neg p))^\# = 
    Qx_1 \vee \forall x_2 (Rx_1x_2 \rightarrow (Px_2 \wedge \exists x_3 (Rx_2x_3 \wedge \neg Px_3))),
\label{kpht:eq:fltrans2}
\end{align}
and so on.
Rather than alternating between $x$ and $y$ to avoid clashes, as in~\eqref{kpht:eq:standardTrans1}--\eqref{kpht:eq:standardTrans2}, we \textit{increment} variable indices; but nothing essential has changed.

The patterns of variables occurring in~\eqref{kpht:eq:fltrans1} and~\eqref{kpht:eq:fltrans2} invite generalization. 
Fix a sequence of variables $\bar{x}_\omega= x_1, x_2, \ldots$ \ . 
For all $m \geq 0$, a \textit{fluted $m$-atom}
is an expression $Px_\ell \ldots x_m$, where $\ell \leq m{+}1$, $P$ 
is a predicate of arity $m-\ell{+}1$ (other than the equality predicate), and $x_\ell, \dots, x_m$ is a contiguous sub-sequence
of $\bar{x}_\omega$.
Note that, if $\ell = m{+}1$, then the arity of $P$ is zero, i.e.~$P$ is a proposition letter. We assume that individual constants and function symbols are not present; in addition, for simplicity, we assume the equality
predicate is not available (though this latter assumption is inessential).
We define the sets of formulas $\FLv{[m]}$ (for $m \geq 0$) by simultaneous structural induction as follows:
(i) any fluted $m$-atom is a formula of $\FLv{[m]}$; 
(ii) $\FLv{[m]}$ is closed under Boolean combinations;
(iii) if $\phi$ is in $\FLv{[m+1]}$, then $\exists x_{m{+}1}\, \phi$ and $\forall x_{m{+}1}\, \phi$
are in $\FLv{[m]}$.
The \textit{fluted fragment} of first-order logic is then defined as \smash{$\FL = \bigcup_{m\geq 0} \FLv{[m]}$}. 
Thus, in the fluted fragment: (i) all atomic formulas must all have as their
arguments some contiguous sub-sequence of $\bar{x}_\omega$; 
(ii) all Boolean combinations involve formulas whose last free variable is the same; and
(iii) no quantifier binding a variable $x_k$ has any free variable $x_{\ell}$ with $\ell > k$ in its scope. It is simple to check that, under the presentation just given (where variable indices are incremented), all formulas in the image of $\cdot^\#$ are fluted.

The fluted fragment has a rather complicated genesis. Its origins can be traced back to two papers by W.V.O.~Quine~\cite{kpht:quine69,kpht:quine76b}. Whatever Quine actually intended, the definition given here, which has now established itself, seems first to have been given by W.C.~Purdy~\cite{kpht:purdy96}, who established the decidability of satisfiability.

As with the guarded and unary-negation fragments, the fluted fragment imposes no bounds on the number of variables in formulas or the arity of predicates they involve. By $\FLv{m}$ we denote the 
sub-fragment of $\FL$ which involves at most the variables $x_1, \dots, x_m$, free or bound. That is, $\FLv{m} = \FL \cap \FO^m$. Note that $\FLv{m}$ and $\FLv{[m]}$ are not the same thing:
formula~\eqref{kpht:eq:fltrans2}, for instance, is in $\FLv{[m]}$ just in case $m=1$; however it is in $\FLv{m}$ just in case $m \geq 3$. In fact, the $\FLv{[m]}$ should be regarded merely  as a technical aid in defining \FL: what really interest us are \FL{} itself and it various $m$-variable sub-fragments $\FLv{m}$.
We will need the following notions in the sequel. For any $m \geq 0$, a \textit{fluted $m$-literal} is a fluted $m$-atom or its negation; a \textit{fluted $m$-type} is a maximal consistent collection of fluted $m$-literals. Thus, a fluted $m$-type is just the result of taking an $m$-type and removing any literals that are not in $\FLv{[m]}$. For all $m \geq 0$, the number of number of fluted $m$-types over a signature $\Sigma$ is bounded by $2^{|\Sigma|}$. Remember, we are assuming that equality is not present.

A formula of $\FLv{m}$ ($m \geq 1$) is in {\em normal form}\index{normal form!fluted} if it has the shape
\begin{equation}
	\bigwedge_{i\in I}  \forall x_1 \cdots \forall x_{m{-}1} \left(\mu_i \rightarrow \exists x_m\, \gamma_i\right) \wedge
	\bigwedge_{j \in J} \forall x_1 \cdots  \forall x_{m{-}1} (\nu_j \rightarrow \forall x_m\, \delta_j),
\label{kpht:eq:flunf}
\end{equation}
where $I$ and $J$ are finite sets of indices, the $\mu_i$ and $\nu_j$ are quantifier-free \FLv{m-1}-formulas, and the $\gamma_i$ and $\delta_j$ are quantifier-free \FLv{m}-formulas.
We refer to the conjuncts\linebreak 
$\forall x_1 \cdots \forall x_{m-1} \left(\mu_i \rightarrow \exists x_m\, \gamma_i\right)$ as the \textit{witness requirements} of $\phi$, and to the conjuncts\linebreak  
$\forall x_1 \cdots  \forall x_{m-1} (\nu_j \rightarrow \forall x_m\, \delta_j)$ as the \textit{universal constraints} of $\phi$.
Using a similar argument as for \FOt{} and \GF, any sentence of $\FLv{m}$ can be re-written, in polynomial time, into a normal-form sentence satisfiable over the same domains. Thus, from the perspective of determining (finite) satisfiability, we may henceforth restrict attention to normal-form formulas. Since the case $m=1$ is uninteresting, we assume in the sequel $m \geq2$; in that case, we may
suppose that formulas contain no proposition letters, as their truth-values can simply be guessed.

Given a normal-form $\FLv{m}$-formula of the form~\eqref{kpht:eq:flunf} over a signature $\Sigma$, with $m \geq 3$, we proceed to construct a normal-form formula $\phi'$ of $\FLv{m{-}1}$ over a signature $\Sigma'$, such that $\phi'$ is satisfiable over the same domains as $\phi$. We give only a rough sketch of the construction here. If $\fA \models \phi$ and $\bar{a} = a_1, \dots a_m$ is any $m$-tuple of elements of $A$, we call the $(m{-}1)$-tuple $\bar{a}' = a_2, \dots a_m$ the {\em tail} of $\bar{a}$.
Now let $\Sigma'$ be the result of removing any predicates of arity $m$ from $\Sigma$, but then adding a fresh predicate $P_\zeta$ of arity $m{-}2$, for every fluted
$(m{-}1)$-type $\zeta$ over $\Sigma$. Intuitively, for any tuple of variables $\bar{x}$ of length $m{-}2$, we may read $P_\zeta\bar{x}$ as 
``$\bar{x}$ is the tail of an $(m{-}1)$-tuple whose fluted $(m{-}1)$-type is $\zeta$. It can be shown that, as far as satisfaction of $\phi$ is concerned, it suffices to impose certain conditions
on various $(m{-}2)$-tuples of elements, depending on which predicates $P_\zeta$ they satisfy. These conditions can be expressed  as a normal-form $\FLv{m{-}1}$-formula  
in which the antecedents of the witness requirements and universal constraints are conjunctions of atoms $P_\zeta x_1 \dots x_{m{-}2}$. The resulting 
formula $\phi'$ involves no predicates of arity $m$, but many new predicates of arity $m{-}2$. By choosing the witness requirements and universal constraints of $\phi'$
appropriately, it can be shown that any model of $\phi$ can be expanded to one of $\phi'$ (by interpreting the $P_\zeta$ as suggested), and, conversely, that 
any model of $\phi'$ can be expanded to one of $\phi$ (by interpreting the $m$-ary predicates of $\phi$ appropriately).
We remark that $\phi'$ must contain conjuncts ensuring that the predicates $P_\zeta$ have the requisite interpretations; but these are all of the form
$\forall x_1 \cdots \forall x_{m{-}1} (\zeta  \rightarrow P_\zeta x_2,\dots,x_{m{-}1})$, and hence have the form of universal constraints in $\FLv{m{-}1}$.
By repeatedly applying this procedure, we can transform any normal-form $\FLv{m}$-formula into a formula $\phi^* \in \FLv{2}$ satisfiable over the same domains. Since 
$\FLv{2}$ is included in \FOt, we see that \FL{} has the finite model property. Every time a variable is eliminated, the formula increases in size exponentially, leading to an
upper complexity bound of $(m{-}1)$-\NExpTime{} for $\Sat(\FLv{m})$. 
\begin{theorem}
	The fragment \FL{} has the finite model property. The satisfiability problem for 
	$\FLv{m}$ is in $(m{-}1)$-\NExpTime{} for all $m \geq 3$.
	\label{kpht:theo:flupper}	
\end{theorem}
With a little work, it can be shown that, in the absence of equality, $\Sat(\FLv{3})$ is in
\NExpTime, which means the reductions can stop when we reach $m=3$, rather than $m=2$. This improves the bound in Theorem~\ref{kpht:theo:flupper} to $(m{-}2)$-\ExpTime~\cite{kpht:phst19}.

Turning now to the question of lower bounds, 
define the function
$\ft({k},{n})$, for $n, k \geq 0$, by induction as follows: (i)
$\ft{(0},{n}) = {n}$; (ii) $\ft({k+1},{n}) = 2^{\ft({k},{n})}$.
Thus, $\ft({1},{n}) = 2^n$, $\ft({2},{n}) = 2^{2^n}$, and so on.
Using the technique of (bounded) tiling problems, and writing $\lfloor x \rfloor$ for the largest integer less than of equal to $x$, the following is
also shown in~\cite{kpht:phst19}:
\begin{theorem}
The problem for $\Sat(\FLv{m})$ is
$\lfloor m/2 \rfloor$-\NExpTime-hard for all $m\geq 2$. 
Hence, the satisfiability problem for $\FL$ is non-elementary.
\label{kpht:theo:flu:bigModels}
\end{theorem}
Theorems~\ref{kpht:theo:flupper} and~\ref{kpht:theo:flu:bigModels} leave a 
gap between the lower and upper complexity bounds for $\Sat(\FLv{m})$ which, at the time of writing, it is not known how to close.

Recall that, in the definition of the fluted fragment, we insist that, for any atomic formula to count as a formula of $\FLv{[m]}$, its arguments must form a \textit{suffix} of the word $x_1 \cdots x_m$. The question arises as to what happens when we vary this requirement. Say that an $m$-atom is {\em ordered} if it is of the form $Px_1 \dots x_\ell$, i.e.~if its arguments form a \textit{prefix} of $x_1, \dots x_m$. 
The {\em ordered} fragment of first-order logic is the fragment defined exactly as for the fluted fragment above, except that clause (i) 
says that $m$-atoms must be ordered (instead of fluted). Thus, for example,
$\forall x_1 \big(Px_1 \rightarrow \exists x_1 (Rx_1x_2 \wedge Qx_1 )\big)$ is an ordered, but not a fluted, formula. This fragment---which is actually what Quine may originally have had in mind in~\cite{kpht:quine76b}---was discovered independently in 1990 by A.~Herzig, who proved that its satisfiability problem is \PSpace-complete, via a reduction to the satisfiability problem for the modal logic KD~\cite{kpht:herzig90}. Generalizing, let us say that an $m$-atom is {\em forward} if its sequence of arguments form an \textit{infix} (factor) 
of the word $x_1 \cdots x_m$. Then we may define the {\em forward fragment} analogously to the fluted and ordered fragments, except that, in clause (i), $m$-atoms are required to be forward (rather than fluted or ordered)~\cite{kpht:bj22}. It is easy to see that the forward fragment generalizes the ordered and fluted fragments. It is possible to show
via a simple reduction to the fluted fragment that the 
satisfiability problem for the $m$-variable forward fragment is likewise in $(m{-}2)$-\NExpTime. We consider a further generalization of the forward fragment in
Sec.~\ref{sec:combinations}.

\subsection{Quantifier-prefix fragments}
\label{kpht:sec:qpf}
Early research on the satisfiability problem for fragments of first-order logic was confined to 
a family of fragments defined in terms of \textit{quantifier prefixes}. We end this survey of basic decidable fragments of first-order logic with a summary of these results.
%
%
A formula $\phi$ is in {\em prenex form} if 
it has the shape $Q_1 x_1 \cdots Q_n x_n \, \psi$, where
each $Q_i$ is either $\forall$ or $\exists$, and $\psi$ is quantifier-free. The \textit{quantifier prefix} of $\phi$ is the word $Q_1\cdots Q_n$.
It is a standard result that every first-order formula is logically equivalent to one in prenex form. 
Following common practice, we specify collections of quantifier prefixes by means of words over the alphabet $\set{\forall, \exists, \forall^*, \exists^*}$, where $*$ means ``any number of'' (possibly zero). 
Any such word $w$ thus describes a fragment of first-order logic: specifically, we denote by $[w]_=$ the fragment consisting of the function-free, first-order formulas in prenex-form whose 
quantifier prefixes match $w$; and we denote by $[w]$ the sub-fragment consisting of the equality-free formulas of $[w]_=$.
A fragment specified in this way is a {\em quantifier-prefix fragment}. Predicates of any arity, including 0, are permitted, 
as are individual constants. In this section, we shall concern ourselves with the satisfiability problems $\Sat([w]_=)$ and $\Sat([w])$
for various $w$. 

Three maximal quantifier-prefix fragments may be identified for which satisfiability is decidable. 
These are: 
(i) the {\em Bernays-Sch\"{o}nfinkel fragment} $[\forall^*\exists^*]_=$ (all existential quantifiers precede all universal quantifiers)~\cite{kpht:bs28};
(ii) the \textit{Ackermann fragment} $[\exists^*\forall\exists^*]_=$ (a single universal quantifier possibly flanked existential quantifiers)~\cite{kpht:kv90}; and 
(iii) the \textit{G\"{o}del fragment} $[\exists^* \forall^2 \exists^*]$  
(two neighbouring universal quantifiers possibly flanked by existential quantifiers, but no equality)~\cite{kpht:goedel33,kpht:kalmar33,kpht:schuette34}.
We have the following results.
\begin{theorem}
	The fragment $[\exists^*\forall^*]_=$ has the finite model property, and the satisfiability problem for any fragment between $[\forall^*]$  and $[\exists^*\forall^*]_=$ is $\NExpTime$-complete.
	\label{kpht:theo:bs} 
\end{theorem}
\begin{theorem}
	The satisfiability problem for any fragment between $[\forall\exists^*]$ and $[\exists^*\forall\exists^*]$ is $\ExpTime$-complete.
	\label{kpht:theo:ack} 
\end{theorem}
\begin{theorem}
	The fragment $[\exists^*\forall\exists^*]_=$ has the finite model property, and the satisfiability problem for any fragment between $[\forall\exists^*]_=$ and $[\exists^*\forall\exists^*]_=$ is \NExpTime-complete.
	\label{kpht:theo:kv} 
\end{theorem}

The upper bound of Theorem~\ref{kpht:theo:bs} is trivial: by Skolemizing any $[\exists^*\forall^*]_=$-formula $\phi$ (replacing the existentially quantified variables with constants), we see that $\phi$ has a model of size bounded by the total number of variables and constants occurring in it.  Any such structure can be written down in space bounded by an exponential function of 
$\sizeof{\phi}$, from which it easily follows, as we saw for $\FOMon$, that $\Sat([\exists^*\forall^*]_=)$ is in \NExpTime. 
A matching lower bound can again be established by coding bounded tiling problems, as for \FOMon{} (Theorem~\ref{kpht:theo:mon}); however,
the availability of predicates of arbitrary arity and at least two individual constants is essential
(for details of the coding, see~\cite[pp.~258 ff.]{kpht:bgg97}).
Theorems~\ref{kpht:theo:ack} and~\ref{kpht:theo:kv} establish that decidability is retained when the prefix contains just one universal quantifier, though with a drop in complexity if
equality is absent. In the latter case, the finite model property and upper complexity bound can be established by proving a small model lemma of the kind we encountered above, though the construction is more involved (see ~\cite{kpht:kv90});
the lower bound can be shown by reduction to exponential-sized tiling problems as for \FOMon{} and \FOt. For Theorem~\ref{kpht:theo:ack}, the upper complexity bound can be obtained using the technique of {resolution theorem proving with atom-orderings}. 
Let $\phi \coloneqq \exists x_1 \cdots \exists x_m \forall y \exists z_1 \dots \exists z_n \, \psi$ be a formula in this fragment. 
Skolemizing, we see that $\phi$ is satisfiable over the same domains as the formula $\forall y \, \psi'$, where $\psi'$ is obtained from $\psi$ by replacing 
the variables $x_1, \dots, x_m$ by fresh individual constants, and the variables $z_1, \dots, z_n$ by the corresponding terms  
$f_1(y), \dots, f_n(y)$ featuring fresh unary function-symbols. We can then compute, in polynomial time, a set of clauses 
$\Gamma$ in the single variable $y$, such that $\forall y\, \psi'$ is satisfiable if and only if $\forall y\, \bigwedge \Gamma$ is. 
This latter condition may then be determined 
by means of atom-ordered resolution theorem-proving, which is known to be sound and complete for first-order logic. By employing an atom-ordering in which functional atoms
are selected for resolution over non-functional ones, we can ensure that the functional depth of any
clauses inferred from $\Gamma$ never increases (for a textbook treatment, see e.g.~\cite[Sec.~5.4.1]{kpht:ph23}). Hence, after at most exponentially
many steps, we reach saturation, after which no new clauses can be derived: then $\Gamma$ is satisfiable if and only if, at the end of this process, the empty clause
$\bot$ has not been derived. A matching lower bound, even for $[\exists^*\forall\exists^2]$, can be obtained by encoding runs of alternating polynomial space Turing machines, using the fact that $\ExpTime = \APSpace$~\cite{kpht:cks81}. Regarding Theorem~\ref{kpht:theo:kv},
a matching lower bound can be obtained for the fragment $[\exists^2\forall\exists^*]_=$, even without individual constants. 
If the number of \textit{trailing} existential quantifiers in the quantifier prefix is restricted, however, we generally observe a drop in complexity, especially for 
Theorem~\ref{kpht:theo:kv}. We consider here satisfiability for the fragments $[\exists^\alpha\forall\exists^\beta]$ and $[\exists^\alpha\forall\exists^\beta]_=$ 
{\em but without individual constants} where $\alpha$ is either a non-negative integer or $*$,
and $\beta$ is either a positive integer or $*$. If $\beta = 1$, then both problems are \PSpace-complete whatever $\alpha$ is. 
If $\beta > 1$ and finite (i.e.~not $*$), then  both problems are \ExpTime-complete whatever $\alpha$ is. If $\beta$ is $*$, then 
$\Sat([\exists^\alpha\forall\exists^\beta])$ is \ExpTime-complete whatever $\alpha$ is, while 
$\Sat([\exists^\alpha\forall\exists^\beta]_=)$ is \ExpTime-complete as long as $\alpha \leq 1$, and \NExpTime-complete otherwise.
(For an overview, see~\cite{kpht:kojelis22}.)

Quantifier prefixes containing two adjacent universal quantifiers present a greater challenge. The next two theorems are highlights of the study of decidable fragments of first-order logic.
\begin{theorem}
	The fragment $[\exists^*\forall^2\exists^*]$ has the finite model property, and its satisfiability problem is \NExpTime-complete.
	\label{kpht:theo:goedel} 
\end{theorem}
For the upper complexity bound, we show that a $[\exists^*\forall^2\exists^*]$-formula $\phi$ is satisfiable if and only if there exists a {\em certificate of satisfiability} in the form 
of a finite data-structure satisfying a certain collection of easily checkable conditions. From any model of $\phi$, a certificate can be read off; and from any certificate, a model can be 
constructed. The simplest of these constructions, due to L.~Kalm\'{a}r~\cite{kpht:kalmar33},
yields models of $\phi$ which are in general infinite; however, using a difficult argument, 
K.~G\"{o}del~\cite{kpht:goedel33} was able to construct finite models, thus yielding---in addition to the decidability result---the finite model property. Careful analysis of these certificates of satisfiability
shows that, when they exist, they can be written down and verified in time bounded by an exponential function of $\phi$, thus yielding the upper complexity bound. 
An alternative proof of the finite model property employing probabilistic methods, was given by Y.~Gurevich and S.~Shelah~\cite{kpht:gs83}. 

In the final sentence of~\cite{kpht:goedel33}, G\"{o}del asserted that decidability of the satisfiability problem for $[\exists^*\forall^2\exists^*]$
extends to the fragment $[\exists^*\forall^2\exists^*]_=$. This claim was later refuted by W.~Goldfarb~\cite{kpht:goldfarb84}, who proved
\begin{theorem}
	The problems $\Sat([\forall^2\exists^*]_=)$ and $\FinSat([\forall^2\exists^*]_=)$ are undecidable.
	\label{kpht:theo:upf} 
\end{theorem}
Goldfarb's strategy was to write a satisfiable collection of axioms in this fragment all of whose models embed a copy of the natural numbers with the successor relation. In the presence of these axioms, it is possible to encode any formula of the fragment $[\forall\exists\forall]$ as a formula in the fragment $[\forall^2\exists]$ (and hence in the G\"{o}del fragment), in such a way as to preserve
(un)satisfiability. Since, as we report below in Theorem~\ref{kpht:theo:undecPrefix}, 
$\Sat([\forall\exists\forall])$ is unsatisfiable, the same applies to 
$\Sat([\exists^*\forall^2\exists^*]_=)$. In fact, it can be shown---though the details are involved---that the
\emph{minimal G\"odel fragment with equality}, $[\forall^2\exists]_=$ is also undecidable for satisfiability and finite satisfiability~\cite{kpht:goldfarb84} (see also~\cite[Sec.~4.3]{kpht:bgg97}).

All quantifier prefix classes $[w]$ or $[w]_=$ not included in those discussed above permit (prenex) formulas with {\em either} 
(i) two universal quantifiers separated by an existential quantifier or (ii) three universal quantifiers followed by an existential quantifier.
We have:
\begin{theorem}
	The satisfiability and finite satisfiability problems for both $[\forall \exists \forall]$ and $[\forall \forall \forall \exists]$ are undecidable.
	\label{kpht:theo:undecPrefix}
\end{theorem}
The proof uses codings of infinite tiling problems similar to that outlined above for $\FO^3$ (Theorem~\ref{kpht:theo:fo3}). We refer the reader to~\cite[Sec.~3.1]{kpht:bgg97} for details.

\medskip
We end this section with an intriguing extension \MK{} of the fragment $[\exists^*\forall^2\exists^*]$, proposed by S.~J.~Maslov~\cite{kpht:mas71}.
(Actually, Maslov introduced the dual fragment $\mathcal{K}$ and considered its validity problem.)
For simplicity we present its formulas in prenex form, with initial existential quantifiers Skolemized (for a slightly more general definition see \cite{FKM24, HS99}). They are then of the shape
$\forall \bar{x} (Q_{1}y_{1} \ldots Q_m y_m \, \psi)$
where the $Q_i$ are quantifiers, $\psi$ is
a quantifier-free formula without equality (individual constants are allowed), 
and every atom of $\psi$ satisfies one of the following conditions: (i) it contains at most one variable, (ii) its 
variables are precisely $\bar{x}$, or (iii) it contains an existentially quantified variable $y_i$, and no
$y_j$ with $j>i$.
Maslov proved the decidability of \MK{} using an approach he called the inverse method (\cite{kpht:mas71}, see also \cite{kpht:lif89}).
Various subsequent treatments \cite{FLTZ93,HS99,FLHT01} reproved this result using resolution theorem proving (as for the fragment $[\exists^*\forall\exists^*]$ in Theorem~\ref{kpht:theo:ack}).  The 
 exact complexity was established in \cite{FKM24} via a model theoretic approach.
It is shown there that \MK{}  has the finite model property, with an exponential bound on the size of minimal models,
and hence its satisfiability is \NExpTime-complete (the lower bound is inherited from the G\"odel fragment).
\MK{} is not closed under conjunctions, but all the above results hold also for 
\CMK{}, the class of conjunctions of sentences in \MK{}.
We note that normal form \UFOne{}  sentences (without equality) are in \CMK{}, and hence  polyadic modal logic can be easily reduced to \CMK{}.

%% file: combinations.tex
In the previous section we encountered four fragments of first-order logic arising naturally from  
the standard translation of modal logic: the two-variable fragment, \FOt, the guarded fragment \GF{}, the unary negation fragment, \UNFO, and
the fluted fragment \FL{}. We showed that each has the finite model property, and we obtained bounds on the complexity of satisfiability.
It is natural to ask whether we can {combine} two or more of these fragments to yield larger fragments still decidable for satisfiability. 
We begin with some negative results.

\begin{theorem}\label{t:limits_for_combinations}
It is undecidable to check satisfiability of sentences of the form $\phi_1 \wedge \phi_2$ where
\begin{enumerate}[(i)]
\item $\phi_1$ is in \FOt{} and $\phi_2$ is in  \GF{},
\item $\phi_1$ is in \FL{} and  $\phi_2$ is in \GF{} (both without equality),
\item $\phi_1$ is in \FOt{} and $\phi_2$ is in \UNFO{} (both without equality),
\item $\phi_1$ is in \FL{} and  $\phi_2$ is in \UNFO{} (both without equality).
\end{enumerate}
\end{theorem}

For part (i) we use the result of Theorem~\ref{kpht:theo:upf}, that the class $[\forall\forall\exists]_=$ (the {minimal G\"odel  fragment with equality}) is undecidable. 
Given a formula $\phi$ from this  fragment we take $\phi_1=\forall x y\, Uxy$ and $\phi_2=\forall x y \big(Uxy \rightarrow \exists z \big(Gxyz \wedge \phi(x,y,z)\big)\big)$,
where $G$ is a fresh relation symbol. That is, $U$ works in $\phi_2$ as an auxiliary binary guard true everywhere, and $G$ is dummy. 
Obviously $\phi_1$ is in \FOt{} and $\phi_2$ in \GF; moreover, $\phi$ is satisfiable if and only if  $\phi_1 \wedge \phi_2$ is. 
We note that admitting equality in $\phi_2$ is crucial as the G\"odel fragment without equality is decidable (Theorem~\ref{kpht:theo:goedel}).
For part (ii), and noting the absence of equality, 
we use the fact that the prefix fragment $[\forall\exists\forall]$ is undecidable for satisfiability (Theorem~\ref{kpht:theo:undecPrefix}).
Given a formula $\phi$ from this class we take
$\phi_1=\forall xyz (U_3 xyz \wedge U_2 yz \wedge U_1 z)$ and $\phi_2=\forall x( U_1 x \rightarrow \exists y ( U_2 xy \wedge \forall z (U_3 xyz \rightarrow \phi(x,y,z))))$.
Here the $U_i$ work as auxiliary guards true everywhere. Again $\phi$ is satisfiable if and only if  $\phi_1 \wedge \phi_2$ is.
For parts (iii) and (iv) we use the fact that $\UNFO$ with negations of three binary relations $E_1, E_2, E_3$ is undecidable as
shown (in effect) 
in \cite{kpht:stc13}.
Given a sentence $\phi$ from this class  we form the \UNFO{}-sentence $\phi_2$ by replacing in $\phi$, for every $i=1,2,3$, each occurrence of $\neg E_i xy$ by $\bar{E}_i xy$, where the $\bar{E}_i$ are fresh binary symbols, and take $\phi_1$ to be
$\bigwedge_{i=1}^{3} \forall xy (\bar{E}xy \leftrightarrow \neg Exy)$. It is clear that $\phi_2$ is in \FOt{} and in \FL{} and that $\phi$ is satisfiable if and only if  $\phi_1 \wedge \phi_2$ is. 

On the positive side, the unions of the remaining pairs of basic fragments, namely \FOt{} and \GF{} (without equality), \UNFO{} and \GF{}, and finally 
\FOt{} and \FL, are all included in fragments of \FO{} decidable for satisfiability. We present them in detail below.

\subsection{The triguarded fragment}
A simple idea idea for combining \FOt{} and \GF{} is to relax the definition of the latter by requiring guards only for subformulas with at least three free variables.
The resulting formalism is called the \emph{triguarded fragment}, \TGF. 
Formally, we define \TGF{} as the smallest set of formulas closed under the rules (i)--(iii) defining \GF{} and an additional rule: 
(iv) if $\psi$ is in $\TGF$ with $|\vars(\psi)| \le 2$, then $\forall x\, \psi$ and $\exists x\, \psi$  (where $x \in \vars(\psi)$) are in \TGF.
The fragment \TGF{} was defined by S.~Rudolph and M.~{\v{S}}imkus \cite{rs18}, though similar ideas can be traced back 
to  Y.~Kazakov’s PhD thesis \cite{kaz06}, where the fragment \GF|\FOt{} is introduced, and to  P.~Bourhis, M.~Morak and A.~Pieris \cite{bmp17}, who 
define \GF{} \emph{with binary cross product}, \GF$^{\times_2}$.

It is obvious that \TGF{} includes \GF{} and \FOt{} (the latter is ensured by rule (iv)).
It goes beyond them, however, as it contains, e.g., the sentence $\forall xy (Px \wedge Qy \rightarrow \exists z Szxy)$, expressible in neither \FOt{} nor \GF{}.
Actually, \TGF{} can simulate the whole G\"odel fragment,
that is the class of all prenex sentences of the form $\exists \bar{u} \forall xy \exists \bar{z} (\psi(\bar{u}, x,y,\bar{z}))$. 
Indeed, any such formula has an equisatisfiable \TGF{}-sentence obtained by eliminating the leading existential quantifiers, adding a dummy guard $G(x,y,
\bar{z})$, and treating the variables from $\bar{u}$ as individual constants:
$\forall xy \exists \bar{z} ((x,y,\bar{z}) \wedge \psi(x,y,\bar{z}))$, where $G$ is a fresh relation symbol of the appropriate arity. 
We recall that this embedding of G\"odel fragment is the reason for undecidability of \TGF{} with equality (cf.~the proof of Theorem~\ref{t:limits_for_combinations} (i)). An alternative undecidability proof, via a direct grid encodings, is given in \cite{rs18}.

\begin{theorem}
\Sat(\TGF) and \FinSat(\TGF) with equality are undecidable.
\end{theorem}

Decidability is regained when equality is not allowed.
We sketch a proof of this fact here; for a detailed presentation, see \cite{rs18}.
Instead of \TGF{} we work with the equivalent logic \GFU{} whose set of formulas
is defined precisely as for \GF{}, but a distinguished binary symbol $\UU$ is required to be interpreted as the universal relation---that is, must be true everywhere. A structure interpreting $\UU$ this way is called $\UU$-\emph{biquitious}. Satisfiability of \TGF{} can be straightforwardly reduced to \GFU{}: given a \TGF{} sentence one only needs to add an atom  $\UU{xy}$ as the guard wherever it is missed. 
Again, we may restrict our attention to normal form formulas as in (\ref{kpht:eq:normalFormGFk}). The following lemma is crucial.

\begin{lemma} \label{l:tgf}
A normal form \GFU{} sentence $\phi$ is satisfiable if and only if there is a set of $\UU$-biquitous $1$-types $T_1$ and a set of guarded $\UU$-biquitous types $T$ such that: (i) $T$ contains no bad types; (ii) there is a type in $T$ satisfying the initial conjunct; (iii) for every $\sigma \in T$ only $1$-types from $T_1$ are realized in $\sigma$; and (iv) for every pair of $1$-types from $T_1$ there is 
a $2$-type in $T$ realizing both of them (as distinct elements). 
\end{lemma}

The proof of the left-to-right direction is easy: We take a model $\fA$ of $\phi$. By Lemma 6.2.26 in \cite{kpht:bgg97} we may assume that every $1$-type in $\fA$ is realized at least twice (what is crucial here is that the logic does not allow equalities). Take $T_1$ to be the set of $1$-types realized in $\fA$ and $T$ to be the set of all guarded types realized in $\fA$.  It is readily verified that the conditions (i)--(iv) from Lemma \ref{l:tgf} are then satisfied. In the opposite direction we modify the construction for \GF{}
justifying Theorem \ref{kpht:theo:gf}, so that after creating a copy of a new type we execute the following step: for every pair $a_1, a_2$ of distinct elements in the current structure---say of $1$-types $\alpha_1, \alpha_2$---if they are not connected by $\UU$, then find a $2$-type in $T$ containing a pair of distinct elements realizing $\alpha_1$ and $\alpha_2$ (guaranteed to exist by condition (iv)), and declare $a_1, a_2$ to have this $2$-type. As in the case of $\GF$, if this process is executed in a fair way (older guarded tuples of elements are provided witnesses first), its natural limit structure will be a $\UU$-biquitous structure satisfying $\phi$.

Using Lemma \ref{l:tgf} one can easily decide \TGF{}/\GFU{} satisfiability: it suffices to guess $T_1$ and then compute $T$ as we do in the case of \GF{}, but 
restricting the initial set of ($U$-biquitous) types to those realizing only $1$-types from $T_1$, and verifying additionally condition (iv) 
during the elimination process.
In the absence of individual constants this gives a \TwoExpTime-complexity bound: the number of $1$-types is then singly exponential,
so we have doubly exponentially many possible guesses for $T_1$ and each of them is followed by a doubly exponentially long computation. In the presence of individual constants, however, this procedure
works in $\TwoNExpTime$, since the number of possible $1$-types becomes doubly exponential (indeed, given a single constant $c$, and a relation symbol $R$ of arity $n$, a $1$-type needs to specify truth-values of $R$ on $2^n$ tuples built out of $c$ and $x_1$).
  This turns out to be optimal:

\begin{theorem}
$\Sat(\TGF{})$ without equality is decidable. 
This problem is\linebreak
\TwoNExpTime-complete. It becomes \TwoExpTime-complete if individual constants are not allowed.
\end{theorem}

A \TwoExpTime-complexity upper bound in the absence of individual constants follows from \cite{kaz06}, or \cite{bmp17}\footnote{A footnote in the latter claims that the result holds also in the presence of equality but it was later refuted by the authors.}; the lower bound is inherited from \GF. The case with individual constants and the case of bounded arities were properly treated in \cite{rs18}.
It is proved in \cite{kr21} that \TGF{} retains the finite model property.
Interestingly, the probabilistic proof for \GF{} described in Sec.~\ref{kpht:sec:guarded} can also be easily adapted to work for \TGF{} (see \cite{kpht:fiu26}).
\begin{theorem}
\TGF{} has the finite model property. 
\end{theorem}



\subsection{The guarded negation fragment}
We consider next a fragment including \UNFO{} and \GF{}.
The Guarded Negation Fragment, \GNFO, was proposed by V.~Bar\'any,  B.~ten Cate and L.~Segoufin in \cite{kpht:bcs15}. \GNFO{} is the least set of formulas
such that (i) \GNFO{} contains all atomic formulas, including equalities, (ii) \GNFO{} is closed under disjunction, conjunction and existential quantification,
 (iii) if $\psi(\bar{y})$ is in $\GNFO{}$ and $\gamma(\bar{x},\bar{y})$ is an atom mentioning every variable from $\bar{y}$,
    then $\gamma(\bar{x}, \bar{y}) \wedge \neg \psi(\bar{y})$ belongs to \GNFO. 
If, in Item (iii), $\bar{y}$ has only one variable $y$ then $\neg \phi(y)$ may be guarded by $y=y$, 
and this dummy guard is often omitted. Individual constants and equalities are permitted. Universal quantification is not directly supported.

Let us see that \GNFO{} indeed unifies \UNFO{} and \GF{}. 
On the one hand, \UNFO{} is contained in \GNFO{}, since in \UNFO{} negation can be used only before subformulas with at most one free variable. On the other hand,
any \GF{} sentence $\phi$ can be easily translated
into an equivalent \GNFO{} sentence by transferring guards of quantifiers to negations. Assume with loss of generality that $\phi$ is written without universal quantifiers. Let $\neg \chi(\bar{x})$ be a subformula of $\phi$. Since $\phi$ is a sentence, $\neg \chi(\bar{x})$ appears in the scope of an (inner-most) existential quantifier: $\exists \bar{x} \bar{y} (G\bar{x}\bar{y} \wedge \ldots)$. We replace $\neg \chi(\bar{x})$ by $G\bar{x}\bar{y} \wedge \neg \chi(\bar{x})$, which 
produces an equivalent formula, with a guard for $\neg \chi(\bar{x})$. We repeat this step for all negated subformulas, eventually obtaining a \GNFO{} sentence.
An example of a  \GNFO{} sentence not equivalent to any \UNFO{} or to any \GF{} sentence is $\exists xy (Exy \wedge \neg \exists uvw (Exu \wedge Evw \wedge Ewy))$. It can be shown that these sentence is not invariant under appropriate variants of bisimulation (see \cite{kpht:stc13} for more UN-bisimulation and \cite{kpht:avbn98,GHO02} for more on guarded bisimulations).

Decidability of the satisfiability problem for \GNFO{} is shown in  \cite{kpht:bcs15} via a reduction to the problem of UCQ-\emph{query entailment} by \GF{}-theories (see also Section \ref{sec:beyondSat}). To define the latter we recall that a \emph{conjunctive query}, CQ, is a sentence of the form $\exists \bar{x}\, \psi(\bar{x})$, where
$\psi$ is a conjunction of atoms; and a \emph{union of conjunctive queries} (abbreviated UCQ), is a disjuntion of CQs.
The problem is defined as follows: given a \GF{} formula $\phi$ and a UCQ $q$, determine whether every model of $\phi$ satisfies $q$. This is equivalent to determining (un)satisfiability of the sentence $\phi \wedge \neg q$. Let the \emph{height} of a UCQ be the maximum size of its CQs.
The following theorem is proved in  \cite{kpht:bgo14}.

\begin{theorem} \label{t:gfqueries}
The problem of UCQ-query entailment by \GF{}-theories is decidable and \TwoExpTime-complete. More precisely,
checking if $\psi \wedge \neg q$ is unsatisfiable, for a \GF{} formula $\psi$  and a UCQ $q$ of height $h$, can be done in time $|q|\cdot 2^{(h|\psi|)^{O({h|\psi|})}}$. Moreover, whenever $\phi \wedge \neg q$ is satisfiable, it has a finite model of size $2^{(h|\psi|)^{O({h^2|\psi|})}}$.
\end{theorem}

The reduction (see Lemma 3.1 and Proposition 3.2 in \cite{kpht:bcs15}) proceeds as follows. First, a given \GNFO{} formula $\psi$ is converted in polynomial time into an 
equisatisfiable formula $\psi^* \wedge \neg q$, where $\psi^*$ is in \GF{} and $q$ is positive existential (that is, it uses only $\exists$, $\vee$ and $\wedge$). This process employs a standard renaming technique, consisting in  replacing, in a bottom-up fashion, occurrences of guarded negation by atomic formulas using fresh relation symbols, and appropriately axiomatising 
 those symbols. Then $q$ is converted with an exponential blow-up into a UCQ $q^*$. Importantly, the height of $q^*$ is polynomial
in the length of the input formula. Hence, using Theorem~\ref{t:gfqueries} we get the finite, doubly exponential model property, and the \TwoExpTime-upper bound on the satisfiability problem for \GNFO{}. 
With a corresponding lower bound inherited from \UNFO{}  (cf.~Theorem~\ref{kpht:theo:unfo}) or from \GF{} (cf.~Theorem~\ref{kpht:theo:gf}) we have:
\begin{theorem} \label{t:gnfosat}\GNFO{} has the finite model property. 
\Sat(\GNFO{}) is decidable and \TwoExpTime-complete. It remains \TwoExpTime-hard even for \GNFO$^3$.
\end{theorem}

%
%

The positive results of this section extend to scenarios with relaxed notions of guards (packed/clique/loose) mentioned in Section \ref{kpht:sec:guarded} {\cite{kpht:bcs15}. 


\subsection{The adjacent fragment}
\label{sec:adjacent}
We end this section with a fragment including both \FOt{} and \FL{}. 
Because of space limitations, we can only summarize the known results here: details may be found 
in~\cite{kpht:bkph25}.
Recall that \FL{} is defined as the union of the languages $\FLv{[m]}$, and that the recursive definition $\FLv{[m]}$ features \textit{fluted} $m$-atoms, i.e.~having the form $P\bar{x}$, where
$\bar{x}$ is a suffix of the word $x_1 \cdots x_m$. Say that an $m$-atom is {\em adjacent} if 
it is of the form $P\bar{x}$, where $\bar{x}$ is a tuple of variables 
chosen from $x_1, \dots, x_m$ in which neighbouring elements have indices differing by at most 1. Thus
$Px_1$, $Rx_1 x_1$, $Rx_1 x_2$, $Rx_2 x_1$ and even $Qx_3 x_2 x_2 x_3 x_4 x_5 x_4 x_3 x_2 x_3$ are adjacent atoms, but $Rx_1 x_3$ is not. Obviously, any fluted $m$-atom is an adjacent $m$-atom.  The {\em adjacent} fragment of first-order logic, denoted \AF{}, is the fragment defined exactly as for the fluted fragment \FL{} (Sec.~\ref{kpht:sec:ordered}), except that clause (i) says that any {\em adjacent} $m$-atom is allowed. (We additionally allow the equality predicate.) It was shown by Bednarczyk {\em et al.}~\cite{kpht:bkph25}:
\begin{theorem}
The fragment $\AF$ has the finite-model-property; moreover, the satisfiability problem for the $m$-variable adjacent fragment is in\linebreak $(m{-}1)$-\NExpTime. 	
\label{theo:kpht:af}
\end{theorem}
The proof follows the same strategy of successive variable elimination as for \FL{}.
The best current lower complexity bound for the $m$-variable adjacent fragment is the same as for $\FLv{m}$, namely $\lfloor m/2 \rfloor$-\NExpTime-hard.
Although \AF{} does not, syntactically speaking, include \FOt,
it was also shown in~\cite[Theorem 4]{kpht:bkph25} that every formula $\phi$ in \FOt{} is logically equivalent to a formula $\psi \in \AF$. Moreover, inspection of the proof shows that $\psi$ can be computed from $\phi$ in polynomial time.
In effect, therefore, we may regard \AF{} as including the combination of the fragments \FOt{} and \FL{}.

The definition of the adjacent fragment as a liberalization of the fluted fragment raises the obvious question: how far can we go? Can we allow other variable orderings in $m$-atoms and still obtain a fragment of \FO{} decidable for satisfiability? The answer this time is negative. It was shown in~\cite[Theorem 5]{kpht:bkph25} that the addition of \textit{any} permitted variable orders for $m$-atoms over and above those allowed in \AF{} yields a fragment whose satisfiability and finite satisfiability problems are undecidable. 


%% file: counting.tex

Propositional {\em graded} modal logic, $\GrmK$, is obtained from ordinary propositional modal logic by adding modalities of the form $\Diamond_{\geq M}$,
$\Diamond_{\leq M}$ and $\Diamond_{{=} M}$, where $M$ is any non-negative integer represented as a bit-string. The semantics are as expected: $\Diamond_{\geq M} \phi$ is true at a world $w$ just in case there are
at least $M$ worlds $w'$ accessible from $w$ such that $\phi$ is true at $w'$; similarly for $\Diamond_{\leq M}$ and $\Diamond_{{=} M}$. On the face of it, such operators lack metaphysical motivation: surely, if there are any 
possible worlds in which something is true, there are infinitely many. However, most logicians have long since ceased to think of modal logics as vehicles for articulating our understanding of necessity and possibility: rather they are just languages interpreted over labelled graphs; and counting vertices in graphs makes perfect sense. We remark that the new operators subsume the old: $\Diamond \phi$ is the same as $\Diamond_{\geq 1} \phi$, and 
$\Box \phi$ the same as $\Diamond_{\leq 0} \neg \phi$. 

As with ordinary (propositional) modal logic, $\mK$, so too with its graded counterpart, $\GrmK$, the satisfiabilty problem is typically studied 
for various {\em frame classes}, that is, under various assumptions on the accessibility relation. 
Over the class of all frames, satisfiability for $\GrmK$ is \PSpace-complete~\cite{kpht:tobies01}, just as for $\mK$. The same complexity bound applies when the conditions of seriality, reflexivity and symmetry are added (severally, or in combination). Over frames where accessibility is both symmetric and transitive, satisfiability for both $\mK$ and $\GrmK$ is \NPTime-complete, and this result is not affected by adding the condition of seriality (equivalently, reflexivity). However, over transitive frames without the assumption of symmetry (with or without the added conditions of reflexivity or seriality), we see a difference: while  $\mK$ remains \PSpace-complete for satisfiability, $\GrmK$ is \NExpTime-complete~\cite{kpht:kp-h09}. All these modal logics have the
finite model property. For further results on the complexity of satisfiability of graded propositional modal logic and its variants, see~\cite{kpht:bkw19}. 
We remark that the logic $\GrmK$ can be used to capture the expressive power of certain sorts of graph neural networks. See the chapter by
Antti Kuuisto and Carsten Lutz in this Handbook.

Returning to 
the standard translation $\cdot^\#$ given in  Sec~\ref{sec:intro}, how might we extend this to
cover propositional \textit{graded} modal logic?
In the context of first-order logic, a {\em counting quantifier} is any expression of any of the forms $\exists_{[\geq M]}$,
$\exists_{[\leq M]}$ or $\exists_{[= M]}$, where $M$ is a non-negative integer represented as a bit string. 
We gloss $\exists_{[\geq M]} x\, \phi$,
as ``There exist at least $M$ $x$'s such that $\phi$'', and similarly
for the other counting quantifiers; the formal semantics is then as expected. Thus we can say that every centipede has at most 382 legs: 
\begin{equation}
\forall x \big(\mbox{cpd}(x)  \rightarrow \exists_{[\leq 101111110]} y \, 
               \big(\mbox{leg}(y) \wedge \mbox{member}(y,x)\big) \big).
\label{kpht:eq:sqcompact}
\end{equation} 
(Apparently, this is the case.) Such formulas can of course be expanded using the standard quantifiers $\exists$, $\forall$ and equality.
However, counting quantifiers are in general exponentially more succinct than their standard first-order re-writings, and feature fewer variables.
Thus, for example,~\eqref{kpht:eq:sqcompact} features a counting subscript with just nine binary digits and only two individual variables;
by contrast, it is possible to show---say, using pebble-game argument---that~\eqref{kpht:eq:sqcompact} is not logically equivalent to any formula of $\FO^k$
for $k \leq 382$. Thus counting quantifiers increase not only succinctness, but also---when considering finite-variable fragments---expressive power. 

Accordingly, we define $\cC^k$ to be the fragment of first-order logic featuring no function symbols or individual constants, and
just $k$ individual variables, but with counting quantifiers allowed. 
With counting quantifiers at our disposal, the required extension of $\cdot^\#$ is given by the clause
\begin{align*}
	& (\Diamond_{\leq M} \phi)^\# \coloneqq \exists_{\leq M} y\big(Rxy \wedge (\phi^\#)^*\big), \qquad & \ 
\end{align*}
together with similar clauses for $\Diamond_\geq$ and $\Diamond_=$. Thus, this 
extended standard translation embeds the language of
propositional graded modal logic into $\Ct$. 

The fragment $\Ct$ lacks the finite model property. Consider the formula $\phi$ given by
\begin{equation} 
	\forall x \exists y\,Sxy \wedge 
	\forall x \exists_{[\leq 1]} y\,Syx \wedge
	\exists x \forall y \neg Syx,
\label{kpht:eq:CtNoFMP}
\end{equation}
stating that the binary relation interpreted by  $S$ is serial and injective, but not surjective. Thus, $\phi$ is satisfied by taking $S$ to be, for instance, the successor relation over that natural numbers; but it is clearly not finitely satisfiable. Nevertheless, 
it was shown 
in~\cite{kpht:gor97,kpht:pst97} 
that
$\Sat(\Ct)$ and $\FinSat(\Ct)$ are decidable; indeed, both problems are in \NExpTime~\cite{kpht:ph05}. We attempt a brief sketch of a proof here.

The first step, as usual, is to establish a normal form. For \Ct-formulas, the relevant normal form is
\begin{equation}
	\forall x \forall y (\alpha \vee x = y) \wedge 
	\bigwedge_{1 \leq h \leq m} 
	\forall x \exists_{=M_h} y (\beta_h(x,y) \wedge x \ne y),
	\label{kpht:eq:nfC2}
\end{equation}
with $\alpha$ and the $\beta_h$ quantifier- and equality-free, over a signature of unary and binary predicates. Using similar re-writing techniques to those employed for \FOt{}, any $\Ct$-sentence $\phi$ can be transformed, in polynomial time, into one of the form~\eqref{kpht:eq:nfC2}, satisfiable over the same domains of size greater than $M = \max_{h=1}^{m} M_h$. Obviously, satisfiability of $\phi$ over domains of size at most $M$ can be tested in non-deterministic exponential time; moreover, \eqref{kpht:eq:nfC2} is not satisfiable over any domains of size at most $M$. Henceforth then, we assume that $\phi$ is a normal-form \Ct-formula.

Let $\Sigma$ be the signature of $\phi$ together with a small (polynomial in $\sizeof{\phi}$) collection of additional unary predicates. These additional predicates simplify the decision procedure; for present  purposes, they may be ignored.
Denote by $\theta$ the disjunction $\beta_1 \vee \cdots \vee \beta_m$, and
call a 2-type $\tau$ over $\Sigma$ a {\em $\theta$-ray-type} if $\models \tau \rightarrow \theta$: thus the 
$\theta$-ray-types are those 2-types that are relevant to witnessing the counting quantifiers in $\phi$.
If $\fA$ is a structure interpreting $\Sigma$, and $a$, $b$ distinct elements of $A$ such that $\fA \models \theta[a,b]$, then we call the ordered
pair $\tuple{a,b}$ a \textit{$\theta$-ray}, and say that this $\theta$-ray 
is {\em emitted} by $a$ and {\em absorbed} by $b$. If $\tau$ is a $\theta$-ray-type, then $\tau^{-1}$,
the 2-type obtained by exchanging the variables $x$ and $y$ in $\tau$, may or may not be a $\theta$-ray-type.
If it is, then we call $\tau$ {\em invertible}. 
There is clearly a bounded number of $\theta$-ray-types, so let them be enumerated, in some
order, as $\rho_1, \dots, \rho_J$ (thus, $J \leq 2^{4|\Sigma|}$). If $\fA$ is a $\Sigma$-structure and $a \in A$, we can count 
the number of $\theta$-rays (of each type) emitted by $a$ in $\fA$. Formally, define the {\em $\theta$-star-type of $a$ in $\fA$},
denoted  $\sttp^\fA[a]$, to be the tuple $\langle \pi, v_1, \dots, v_J \rangle$, where
$\pi = \tp^\fA[a]$ and, for all $j$ \textup{(}$1 \leq j \leq J$\textup{)},
$v_j = | \{ b \in A \setminus \{ a \} : {\rm tp}^\fA[a,b] = \rho_j \} |$. Intuitively, the star-type of $a$
is a description of $a$'s `local environment' as far as $\phi$ is concerned. 

The key idea of our decision procedure is to consider star-types as abstract objects, independent of any particular structure.
Specifically, we define a $\theta$-{\em star-type} to be any
$(J+1)$-tuple $\sigma = \langle \pi, v_1, \dots, v_J \rangle$
where $\pi$ is a 1-type over $\Sigma$ and  the $v_1, \dots, v_J$ are (not necessarily finite) cardinal numbers
satisfying the condition that, for all $j$ ($1 \leq j \leq J$),
$v_{j} > 0$ implies $\models \rho_j \rightarrow \pi$. 
Evidently, if $\fA \models \phi$ and $a \in A$, then $\sttp^\fA[a]$ is a star type. In fact, writing 
$\sttp^\fA[a] = \langle \pi, v_1, \dots, v_J \rangle$, we see that, for all $h$ \textup{(}$1 \leq h \leq m$\textup{)},
\begin{equation*}
	M_h = \sum \{v_j \mid 1 \leq j \leq J, \ \models \rho_j \rightarrow \beta_h\},
\end{equation*}
whence all of the integers 
$v_j$ appearing in $\sttp^\fA[a]$ are bounded by $M$. Now, the number of star-types over the signature $\Sigma$ with entries
bounded by $M$ is also  bounded, and we may enumerate them, in some order, as $\sigma_1, \dots, \sigma_K$. If $\fA \models \phi$, with $\fA$ 
interpreting $\sigma$, then, for each star-type $\sigma_k$ ($1 \leq k \leq K$), there will be some cardinal $w_k$ giving the number of elements of $A$ such that
$\sttp^\fA[a] = \sigma_k$. Assuming, as we may, that $A$ is 
finite or countably infinite, each $w_k$ lies in the set $ \N^* = \N \cup \set{\aleph_0}$. Think of the vector $(w_1, \dots, w_K)$ as a statistical summary of $\fA$: we call it
the {\em histogram} of 
$\fA$, denoted $\Hist(\fA)$. If $\fA$ is finite, then all the $w_k$ are in $\N$.

We now write a system $\cE$ of linear equations corresponding to the formula $\phi$. The variables $x_1, \dots x_K$ of $\cE$ correspond to the star-types $\sigma_1, \dots, \sigma_K$.
Space constraints preclude a full specification of $\cE$ here; we illustrate their character with two examples. The first is an equation restricting which
star-types are allowed to appear at all. Say that a 
star-type $\sigma_k$ is {\em compatible} with $\phi$ if, for each conjunct $\forall x \exists_{=M_h} y (\beta_h(x,y) \wedge x \ne y)$, we have  
$\sum \set{\sigma_k[j] \mid 1 \leq j \leq J \text{ and } \rho_j \models \beta_h} = M_h$. Evidently, in any model $\fA$ of $\phi$, every realized star-type is compatible with $\phi$. Accordingly, we include in $\cE$ the equation
\begin{equation*}
	\sum\set{x_k \mid 1 \leq k \leq K \text{ and $\sigma_k$ is not compatible with $\phi$}} = 0.
\end{equation*} 
For our second example, consider any  {\em invertible} ray-type
$\rho_j$. Its inverse, $\rho_{j}^{-1}$, must occur in the enumeration of ray-types:
say $\rho_{j}^{-1} = \rho_{j'}$. Evidently, the total number of 
$\theta$-rays of types $\rho_j$ and $\rho_{j'}$ emitted throughout $\fA$ must be the same. Accordingly, writing $a_{j,k}$ for the $j$th entry $v_j$ in the $k$th star-type
$\sigma_k = \langle \pi, v_1, \dots, v_J \rangle$, we include in $\cE$ the equations
\begin{equation*}
	\sum_{k=1}^K a_{j,k} x_k = \sum_{k=1}^K a_{j',k} x_k \quad \text{for all $j$, $j'$ such that~$1 \leq j < j' \leq J$ and $\rho_{j'} = \rho_j^{-1}$.}
\end{equation*}
The remaining equations in $\cE$ are similar in character. All of them are straightforwardly shown to be satisfied by the vector $\Hist(\fA)$ 
on condition that $\fA \models \phi$. The non-trivial part of the proof involves showing that, conversely, if $\cE$ has a solution $\bar{w}= (w_1, \dots, w_K)$, 
over $\N^*$, then we can construct a model $\fA \models \phi$ such that $\Hist(\fA) = \bar{w}$. In particular, if $\cE$ has a solution over $\N$ (i.e.~the value $\aleph_0$
does not occur in $\bar{w}$), then $\phi$ has a finite model. Thus, the problem of determining whether $ \phi$ is satisfiable (finitely satisfiable) translates to the problem of determining whether
$\cE$ has a solution over $\N^*$ (over $\N$). 
By constructing $\cE$ with care, we can ensure that, while 
the number of variables in the system $\cE$ is bounded by a doubly-exponential function of $\sizeof{\phi}$, the number of equations in $\cE$ is bounded 
by a singly exponential function of $\sizeof{\phi}$. Using standard results on the solutions of systems of linear Diophantine equations,
we thus obtain an upper complexity bound 
of \NExpTime{} for the problems $\Sat(\Ct)$ and $\FinSat(\Ct)$. For the lower complexity bound, there is no work to do, since we have already observed that the satisfiability problem (= finite satisfiability problem) for the smaller fragment \FOt{} is \NExpTime-hard.
Thus:
\begin{theorem}
	The problems $\Sat(\Ct{})$ and $\FinSat(\Ct{})$ are \NExpTime-complete. 
\label{kpht:theo:c2}	
\end{theorem}

By adding counting quantifiers to the guarded two-variable fragment, \GFt, we obtain
the \textit{two variable guarded fragment with counting}, \GCt. (Care must be taken when specifying the guards that apply to counting quantifiers.) 
The image of the translation $\cdot^\#$ from graded propositional modal logic is included in \GCt
; on the other hand, formula~\eqref{kpht:eq:CtNoFMP} lies in this fragment, which therefore lacks the finite model property.
It was shown in~\cite{kpht:kazakov04} that 
$\Sat(\GCt)$ is in \ExpTime, by reduction to $\Sat(\GFt)$. Using broadly similar ideas to those sketched above, it was shown in~\cite{kpht:ph06} that 
$\FinSat(\GCt)$ is also in \ExpTime, by reduction to the problem of determining whether an (exponentially larger) system of linear equations has a solution over $\Q$, and using Khachiyan's celebrated result that linear programming feasibility is in~\PTime~\cite{kpht:Khachiyan79}.  Since \GCt{} contains the guarded two-variable fragment, \GFt, these complexity bounds are tight:
\begin{theorem}
	The problems $\Sat(\GCt{})$ and $\FinSat(\GCt{})$ are \ExpTime-complete. 
	\label{kpht:theo:gc2}	
\end{theorem}

We remark that the 1-variable fragment with counting, $\Co$ has the finite model property, and that $\Sat(\Co)$ is \NPTime-complete~\cite{kpht:kr07,kpht:ph08}. (The upper bound is by no means obvious.) On the other hand, since $\cC^k$ includes $\FO^k$, its satisfiability and finite satisfiability problems are undecidable for $k \geq 3$, by Theorem~\ref{kpht:theo:fo3}. 
There is no reasonable way of adding counting quantifiers to \GFk, for $k \geq 3$, in such a way as to preserve decidability of satisfiability or finite satisfiability. Similarly, \UNFO{} with two functional binary relations becomes undecidable~\cite{kpht:stc13}. On the other hand, addition of counting quantifiers to the fluted fragment can be done without losing decidability; more precisely, the $m$-variable fragment $\FLv{m}$ with counting quantifiers is decidable in $(m{+}1)$-\NExpTime~\cite{kpht:p-h21}. 

%% file: semanticConstraints.tex
As mentioned at the start of this chapter, a compelling feature of possible-world semantics for modal logic is the correspondence it establishes between  certain axiom schemata defining familiar modal systems and conditions on the accessibility relation between possible worlds. Thus, for example, the system K4, characterized by the axiom schema $\Box \phi \rightarrow \Box \Box \phi$, corresponds to the assumption that accessibility is transitive. 
%
%
%
%
%
%
Such conditions, however, threaten our translation $\cdot^{\#}$ from K into various decidable fragments of first-order logic, since they 
may not be expressible in those fragments. For example, the formula
$\forall x \forall y (Rxy\rightarrow \forall z (Ryz \rightarrow Rxz))$ establishing transitivity of $R$, involves three variables, is not guarded, not fluted, and---when expressed with existential quantifiers---requires negation to be applied to formulas with more than one free variable. 
In this section we investigate the addition of {\em semantic constraints} to the decidable fragments of \FO{} considered above. That is, we ask whether transitivity (or other properties) can be imposed on predicates occurring in these fragments without compromising decidability of satisfiability. 
We concentrate here on \FOt, \GF, \UNFO{} and \FL{} under the stipulation that some number of distinguished binary predicates satisfy a property such as being transitive, being an equivalence relation or being a linear order. 
Most of the decidability results in this section are obtained in the absence of individual constants: the corresponding cases with constants have not been considered in the literature. 

Transitivity often allows one to write infinity axioms in fragments for which this is otherwise impossible. Indeed, the conjunction
$\forall x \neg Rxx \wedge \forall x \exists y Rxy$,
when $R$ is interpreted as a transitive relation, is satisfiable, but has only infinite models. Hence, \FOt{}, \GFt{} and \UNFO{}  over signatures with at least one transitive relation (or one linear order) do not enjoy the finite model property. The same does not apply to $\FLv{2}$, since 
$\forall x \neg Rxx$ is not fluted. As we observe below, $\FLv{2}$ retains the finite model property in the presence of a single transitive relation. 
However, even this fails if we additionally extended the fragment with equality, since $\forall x Rxx$ can be rewritten in fluted form as 
$\forall x\forall y (x=y \rightarrow Rxy)$. 

{\em Equivalence relations} also cause failure of the finite model property, though in this case,
at least two equivalences are required.
Let $P$, $Q$ and $S$ be unary predicates and $R_1$ and $R_2$ binary relations required to be interpreted as equivalence relations. 
	The formula $	\forall x (Px \rightarrow \forall y (R_i xy \wedge Py \rightarrow x = y))$
	states that each $R_i$-class
	contains at most one element satisfying $P$.
	Thus, we can write a formula $\Phi_{\text{inf}}$ in both, \GFt{} and \FLv{2}, expressing the following conditions:
	\begin{enumerate}[(i)]
		\item some element satisfies both $S$ and $P$;
		\item every element satisfying $P$ is $R_1$-equivalent
		to one satisfying $Q$;
		every element satisfying $Q$ is $R_2$-equivalent
		to one satisfying $P$;
		\item $P$ and $Q$ are disjoint;  each $R_1$-class
		contains at most
		one element satisfying $P$; analogously each $R_2$-class contains at most
		one element satisfying $Q$; the $R_2$-class of any element of $S$ is trivial
		(a singleton);
	\end{enumerate}
	An infinite chain on which the predicates $P$ and $Q$ alternate and each $P$ ($Q$) is joined to its successor by $R_1$ ($R_2$)   is a model of  $\Phi_{\text{inf}}$.
	Conversely, every model of $\Phi_{\text{inf}}$ contains an infinite chain of this
	shape: choose some element of $S\cap P$ by (i); then find new
	elements in $Q$ and $P$ along $R_1$- and $R_2$-links in an
	alternating fashion by appeal to condition (ii); these always have to
	be fresh elements in order not to violate (iii). 
	%

The above examples show that, in the presence of semantic constraints, the finite model property is easily lost. 
A few exceptional logics that retain the finite model property and worth mentioning in this context are:
(i) \FOt{} with {\em one} equivalence relation~\cite{kpht:ko05},
(ii) equality-free \GF{} with {\em one}  equivalence relation \cite{kpht:FiukLICS26},
(iii) equality-free \FL{} with {\em one} transitive relation~\cite{kpht:pht19},
(iv) \UNFO{} with {\em any} number of equivalence relations, \UNFOEQ,~\cite{kpht:DanielskiK18}. 
%
In fact, decidability of the extensions under various semantic constraints often depends on the {\em number} of the distinguished relation symbols available. 
Thus, we employ the following notation. Denote by \FOtTk{} (\FOtEk, \FOtLk) the extension of \FOt{} where the signature contains  $k$ distinguished binary relations interpreted as transitive relations (equivalence relations, linear orders);  analogously for other fragments. 
The decidability frontier typically lies around $k=2$; see Table~\ref{kpht:table:frontier} for an overview.
\begin{table}[th]
	\centering
\resizebox{12.2cm}{!}{\begin{tabular}{@{}cc@{}r@{}c@{}lc@{}cl}
		\toprule
		decidable  & complexity &  Sat&/&FinSat & undecidable & & status open \\
		\midrule
		\FOtTo{} & \FinSat{}: in 3-\NExpTime & ?\; &/&{\cite{kpht:ph18}} &  \FOtTt{} & \cite{kpht:ko05} & \Sat(\FOtTo{})	\\
		\GFtTo{} & \TwoExpTime-complete & {\cite{kpht:kieronski05}}&/&{\cite{kpht:kt18}}  & \GFtTt{} & \cite{kpht:ko05} & \GF{1T}  \\
		\FL{1T}  & \Tower-complete     &      \multicolumn{3}{c}{\cite{kpht:pht19}\;\;\;\;\;} & \FLv{2}{3T} &  \cite{kpht:p-ht22} & \FLv{2}{2T} \\
		$\FL_{=}${1T}	& \Tower-complete 	 & \multicolumn{3}{c}{\cite{kpht:p-ht22}\;\;\;\;\;} &      $\FLv{2}_{=}${2T}  & \cite{kpht:p-ht22} &   \\
		\midrule
		\FOtEt{} & \TwoNExpTime-complete & \multicolumn{3}{c}{\cite{kpht:kmpht14}\;\;\;\;\;} &  \FOt{3E} & \cite{kpht:ko05}
		\\
		\GFtEt{} & \TwoExpTime-complete & {\cite{kpht:kieronski05}}&/&{\cite{kpht:kp-ht17}} &  \GFt{3E} & \cite{kpht:ko05} & 
		\\
		$\GF{1E}^*$ & \TwoExpTime-complete & \multicolumn{3}{c}{\cite{kpht:FiukLICS26}\;\;\;\;\;} & \GF{1E}, \GF{2E}  & \cite{kpht:FiukLICS26} &  
		\\
		\FL{2E} & \Tower-complete & \multicolumn{3}{c}{\cite{kpht:p-ht22}\;\;\;\;\;}   & 		 $\FLv{2}_{=}${2E}, \FLv{2}{3E}\  & \cite{kpht:p-ht22} & \\
		\midrule
			\FOt{2L} & in \TwoNExpTime & {\cite{kpht:tz22}}&/&{\cite{kpht:zh16}}
			& \FOt{3L} & \cite{kpht:Kie2011} \\
	\bottomrule
	\end{tabular}
}	
\caption{Decidability frontier for fragments with semantic constraints. 
	The fragments \FOt{}, \GF{} and $\GF^2$ allow equality; \FL{} does not.  We write \FL$_=$ for \FL{} with equality,  and $\GF{1E}^*$ for $\GF{1E}$ without equality. Otherwise, the decidability results hold in the presence of equality, and the undecidability results in its absence.
}
		\label{kpht:table:frontier}
\end{table}

Let us first present an undecidability result for \GFtTt{} (hence also for \FOtTt) shown independently in~\cite{kpht:kieronski05,kaz06}. 
\begin{theorem} The problems 
	$\Sat(\GFtTt{})$ and $\FinSat(\GFtTt{})$ are undecidable.
	\label{kpht:theo:GFtundecidable} 
\end{theorem}

\begin{figure}[thb]
\begin{flushleft}
\resizebox{11.8cm}{!}{	
		\begin{minipage}{13cm}
		\begin{minipage}{6.5cm}
				\begin{center}			
\begin{tikzpicture}[xscale=0.8,yscale=0.7]

					\foreach \x in {1,2,3,4,5,6}
					\foreach \y in {1,2,3,4,5}{
						\draw[color=black,thick,->, >=latex] (\x, \y+0.1) -- (\x, \y+0.9);
						\draw[color=black,thick,->, >=latex] (\x+0.1, \y) -- ($(\x,\y) + (0.9,0)$); 
					}
					
					\foreach \x in {1,2,3,4,5,6}	\draw[color=black,thick,->, >=latex] (\x+0.1, 6) -- (\x+0.9, 6);		
					\foreach \y in {1,2,3,4,5,5}	\draw[color=black,thick,->, >=latex] (7, \y+0.1) -- (7, \y+0.9);
					
					\foreach \x in {1,2,3,4,5,6,7}
					\foreach \y in {1,2,3,4,5,6}
					\filldraw[fill=white] (\x, \y) circle (0.06);			
					
					\draw[ ->, dotted, very thick] (7.5,1) -- (8,1);
					\draw[ ->, dotted, very thick] (1,6.5) -- (1,7);
					\draw[ ->, dotted, very thick] (7.5,6.5) -- (8,7);
					
					\coordinate [label=center:$V$] (A) at (0.7,1.5);
					\coordinate [label=center:$H$] (A) at (1.5,1.3);
					
					\foreach \x in {1,2,3,4,5,6,7} \pgfmathtruncatemacro{\abc}{mod(\x-1,4)} \coordinate [label=center:\phantom{$_{\abc}$}] (A) at (\x, 0.5);
					
			\end{tikzpicture}
\end{center}
			\end{minipage}
			\hspace{0.5cm}
			\begin{minipage}{6.5cm}
				\begin{center}
					\begin{tikzpicture}[xscale=0.8,yscale=0.7]
					%
					\foreach \x in {1,3,5}
					\foreach \y in {2,4}{
						\draw[color=black,thick,->, >=latex] (\x, \y+0.9) -- (\x, \y+0.1);
						\draw[color=black,thick,->, >=latex] (\x+0.1, \y) -- ($(\x,\y) + (0.9,0)$); 
						\draw[color=black,thick,->, >=latex] (\x+1.9, \y) -- ($(\x,\y) + (1.1,0)$); 
						\draw[color=black,thick,->, >=latex] (\x+1, \y+0.1) -- (\x+1, \y+0.9);
						\draw[color=black,thick,dashed,->, >=latex] (\x+0.1, \y+1) to [out=-45,in=235] (\x+0.9, \y+1);
						\draw[color=black,thick,dashed,->, >=latex] (\x+1.9, \y+1) to [out=235,in=-45] (\x+1.1, \y+1); 		 		
					}
					
					\foreach \x in {7}
					\foreach \y in {2,4}{
						\draw[color=black,thick,->, >=latex] (\x, \y+0.9) -- (\x, \y+0.1);
					}
					
					\foreach \x in {1,3,5}
					\foreach \y in {1,3,5}{
						\draw[color=gray!80,very thick,->, >=latex] (\x, \y+0.9) -- (\x, \y+0.1);
						\draw[color=gray!80,very thick,->, >=latex] (\x+0.1, \y) -- ($(\x,\y) + (0.9,0)$); 
						\draw[color=gray!80,very thick,->, >=latex] (\x+1.9, \y) -- ($(\x,\y) + (1.1,0)$); 
						\draw[color=gray!80,very thick,->, >=latex] (\x+1, \y+0.1) -- (\x+1, \y+0.9);
						\draw[color=gray!80,very thick,dash pattern=on 2pt off 2pt,->, >=latex] (\x+0.1, \y+1) to [out=-45,in=235] (\x+0.9, \y+1);
						\draw[color=gray!80,very thick,dash pattern=on 2pt off 2pt,->, >=latex] (\x+1.9, \y+1) to [out=235,in=-45] (\x+1.1, \y+1); 		 		
					}
					
					\foreach \x in {7}
					\foreach \y in {1,3,5}{
						\draw[color=gray!80,very thick,->, >=latex] (\x, \y+0.9) -- (\x, \y+0.1);
					}
					
					\foreach \x in {1,2,3,4,5,6,7}
					\foreach \y in {1,2,3,4,5,6}
					\filldraw[fill=white] (\x, \y) circle (0.06);
					
					\foreach \x in {1,2,3,4,5,6,7} \pgfmathtruncatemacro{\abc}{mod(\x-1,4)} \coordinate [label=center:$_{\abc}$] (A) at (\x, 0.5);
					\foreach \y in {1,2,3,4,5,6} \pgfmathtruncatemacro{\abc}{mod(\y-1,2)} \coordinate [label=center:$_{\abc}$] (A) at (0.5,\y);
					
					\draw[ ->, dotted, very thick] (7.5,1) -- (8,1);
					\draw[ ->, dotted, very thick] (1,6.5) -- (1,7);
					\draw[ ->, dotted, very thick] (7.5,6.5) -- (8,7);
					
					\coordinate [label=center:$B$] (A) at (1.5,2.3);
					\coordinate [label=center:$G$] (A) at (1.5,1.3);
					
					\end{tikzpicture}\end{center}
			\end{minipage}
			
		\end{minipage}		
}
\end{flushleft}
	
	\caption{$\fG$ (left) and its expansion $\fG^+$ (right). $B$ (black) and $G$ (grey) are transitive relations}\label{fig:grid-like-two-transitive}
	
\end{figure}
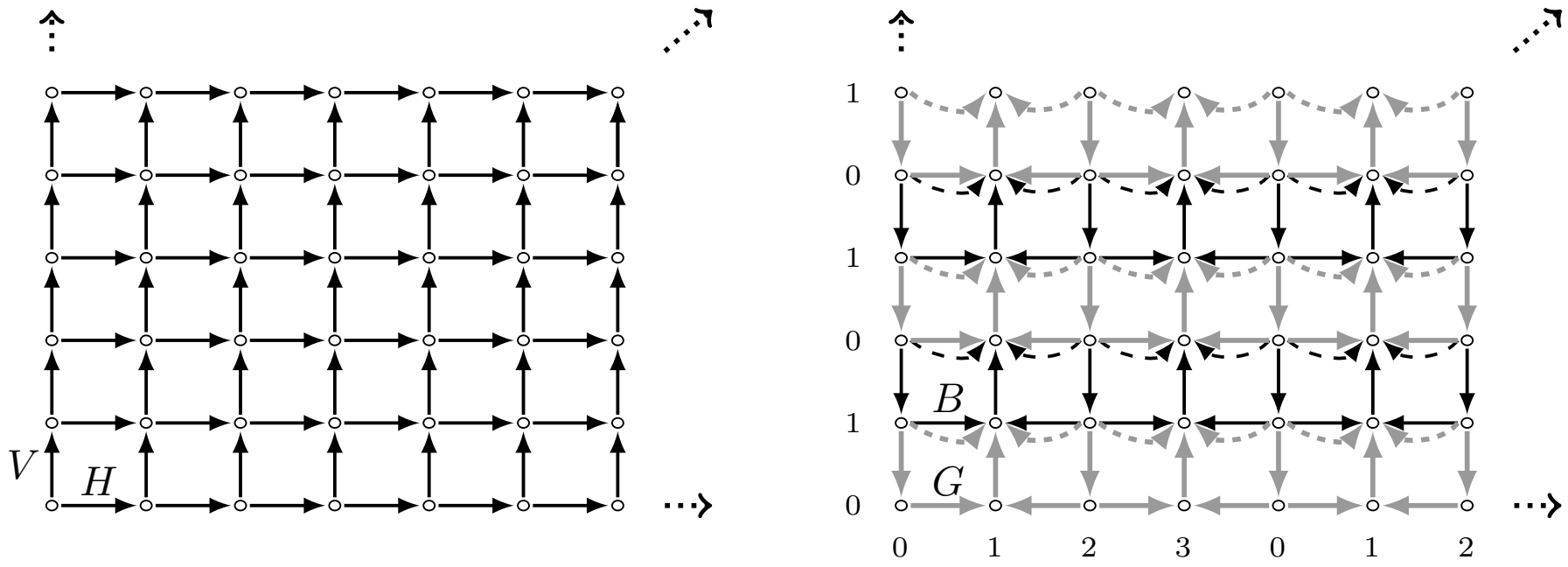

We 
again employ the apparatus of tilings, and concentrate on the satisfiability problem.
For an arbitrary tiling system $\mathcal{T}=(\cC,\cH,\cV)$, we construct, given a sequence of colours $\bar{c}$, a formula $\phi_{\cT, \bar{c}}$ 
satisfiable if and only if $\bar{c}$ is a positive instance of the infinite tiling problem for $\cT$.
We proceed as in the proof of Theorem~\ref{kpht:theo:fo3}, writing $\phi_{\cT, \bar{c}}$ as a conjunction
$\gamma \wedge \phi_{\cT} \wedge \phi_{\bar{c}}$.
We take the conjuncts $\phi_{\bar{c}}$ and $\phi_{\cT}$ to
be exactly as  Theorem~\ref{kpht:theo:fo3}, along with the grid structure $\fG$
(depicted the left part of Fig.~\ref{fig:grid-like-two-transitive}). 
We require a new conjunct $\gamma$ to encode $\fG$, as the corresponding formula in the proof of Theorem~\ref{kpht:theo:fo3} features more than two variables. This is where we make use of transitivity.
Consider the expansion $\fG^+$ of $\fG$ shown in the right part of Fig.~\ref{fig:grid-like-two-transitive}. 
It interprets two further  binary predicates $B$ and $G$ ({\em blue} and {\em green})
as transitive relations, as well as the  unary predicates $A_{ij}$ ($0\leq i\leq 3$, $0\leq j\leq 1$). 
Our formula $\gamma$, in essence, encodes the structure $\fG^+$, and is the conjunction of four simpler formulas. 
We present these, for the sake of readability, as (a)--(d) below.  
Their formulation in \GFt{} is completely straightforward. 

\smallskip\noindent
(a) The $A_{ij}$ partition  the universe.\\
(b) Each element has a horizontal and a vertical successor: $	\forall x (\exists y  Hxy \wedge \exists y Vxy)$.\\
(c) The relations $H$ and $V$ agree with $B$ and $G$ and the unary predicates as intended: for $H$, this can be written as follows ($i+1$ is modulo $4$, and $j+1$ is mod $2$), with $V$ treated analogously:
\begin{multline*}
\forall xy \bigl(Hxy \leftrightarrow \big.\\
\hspace{-7cm}
\big.((Bxy \wedge Gxy \wedge\\ 
\bigvee_{\substack{i=0,2\\j=0,1}} (A_{ij}x \wedge A_{i+1,j}y)) \vee 
					(Byx \wedge Gyx \wedge \hspace{-2mm} \bigvee_{\substack{i=1,3\\j=0,1}} (A_{ij}x \wedge A_{i+1,j}y))\bigr).
\end{multline*}	
(d) Pairs from the same row connected by one transitive relation  are also connected by the other transitive relation:\label{tiling:bg}
				\begin{eqnarray*}
	\forall xy \bigl((\bigwedge_{0\leq i,i'\leq 3} \bigvee_{0\leq j\leq 1} A_{ij}x \wedge A_{i'j}y)  \rightarrow (Bxy \leftrightarrow Gxy)\bigr).
			\end{eqnarray*}

Let us see that $\mathcal{T}$ has an infinite tiling with input $\bar{c}$ if and only if $\phi_{\cT, \bar{c}}=\gamma \wedge \phi_{\mathcal{T}} \wedge \phi_{\bar{c}}$ is satisfiable.
For the left-to-right direction it suffices to expand $\fG^+$ by interpreting the unary predicates $C \in \cC$ in accordance with the solution.
In the opposite direction, take any model $\fA \models \phi_{\cT, \bar{c}}$. We construct a homomorphism $f$ from $\fG$ to $\fA$. 
We first define $f$ on $\N \times \{0 \}$. Set $f(0,0):=a$ for an arbitrary $a \in A$ that starts a horizontal encoding of $\bar{c}$ (such an $a$ exists due to $\phi_{\bar{c}}$). Having defined $f(i,0)$ take $f(i+1,0)$ to be an arbitrary $b \in A$ such
that $\fA \models H(f(i,0),b)$ (existing by (b)). We then proceed inductively. Assume we have defined $f$ on $\N \times \{ j \}$ for some $j \in \N$ in such a way that $\fA \models H (f(i,j), f(i+1,j))$.
Define $f$ on $\N \times \{ j+1 \}$ by taking $f(i,j+1)$ to be an arbitrary $b \in A$  such that $\fA \models V(f(i,j) , b)$ (existing by (b)).
Using transitivity of $B$ and $G$ one can show that $\fA \models H(f(i,j+1), f(i+1, j+1))$ for all $i$. For example, let us go through the case 
when $i=2 \mod 4$ and $j=1 \mod 4$. By assumption $\fA \models H(f(i,j), f(i+1,j)$ and by (c) $\fA \models B(f(i,j), f(i+1,j))$. By (c) (for $V$) we
have that also $\fA \models B(f(i,j+1), f(i,j)) \wedge B(f(i+1,j), f(i+1,j+1))$. By transitivity of $B$ we then have $\fA \models B(f(i,j+1), f(i+1,j+1))$.
By (d) we infer $\fA \models G(f(i,j+1),(f(i+1,j+1)$. Finally, by the right-to-left implication in (c) we conclude that $\fA \models H(f(i,j+1), f(i+1, j+1))$.

Define $t: \N \times \N \rightarrow \cC$ as follows $t(i,j):=C$, where $C \in \cC$ is the colour such that $\fA \models C(f(i,j))$; this is well-defined by $\phi_{\mathcal{T}})$.
It should be clear that this is a valid tiling.

\medskip
The above undecidability results for \GFtTt{} can be strengthened to \GFt{} in the presence of one transitive relation and one equivalence relation~\cite{kpht:kmpht14}. Both 
 satisfiability and finite satisfiability of \GFt{} extended with one transitive relation is \TwoExpTime-complete~\cite{kpht:kieronski05,kpht:kt18}.
 The logic \FOtTo{} has the following status: the finite satisfiability problem is decidable in 3-\NExpTime{} \cite{kpht:ph18}, while the general satisfiability problem remains open (cf.~\cite{kpht:st19}). 
For \FL{}, the issue was largely resolved in~\cite{kpht:p-ht22}. It was shown that \FL{} with equality and one transitive relation lacks the finite model property, but has decidable satisfiability and finite satisfiability problems; the former
problem, restricted to the $k$-variable sub-fragment is shown to be in $k$-\NExpTime, and the latter in  
$(k+1)$-\NExpTime. In the presence of two transitive relations but without equality, the  fluted fragment looses 
the finite model property, with the decidability of satisfiability and finite satisfiability both unknown. 
With either two transitive relations and equality or three transitive relations, satisfiability and finite satisfiability are both undecidable. 

The logic \UNFO{1T} loses the finite model property, however, both the satisfiability and finite satisfiability problems for  \UNFO{} with {\em any} number of transitive relations, \UNFOTR, are decidable and \TwoExpTime-complete; see~\cite{kpht:JungLMS2018,kpht:amarilli2018} for satisfiability and~\cite{kpht:DanielskiK19} for finite satisfiability. This is because \UNFO{} cannot express the kinds of  interactions between the transitive relations featured in condition~(d) in our proof of Theorem~\ref{kpht:theo:GFtundecidable} above.

Turning to equivalence relations, the logic \FOt{} extended with one equivalence relation has the finite model
property, and its satisfiability problem is \NExpTime-complete~\cite{kpht:KO12}, i.e.~of the same complexity as pure \FOt{}. This result implies decidability of \GFtEo{}. Since \GFt{} with one equivalence relation becomes \NExpTime-hard~\cite{kpht:kieronski05}, this yields \NExpTime-completeness of \GFtEo{}. 
Three equivalence relations yield undecidability for \GFt{}~\cite{kpht:KO12,kaz06} (hence also for \FOt{}), as well as for \FLv{2}~\cite{kpht:p-ht23}.  

Recalling the formula $\Phi_{\text{inf}}$ above, two equivalence relations suffice to write infinity axioms in \GFt{}. 
The satisfiability and finite satisfiability problems for \FOtEt{} are \TwoNExpTime-complete~\cite{kpht:kmpht14}. 
For the upper bound it is observed that any satisfiable formula featuring equivalence relations $R_1$ and $R_2$ has a model with exponential-size intersections, i.e.~equivalence classes of the equivalence relation $R_1\cap R_2$. Then the (finite) satisfiability problem is reduced to existence of solutions to systems of linear (in)equalities: for the finite satisfiability problem one needs to check if the system has an integer solution, for the satisfiability problem---if the system has a solution over extended integers. Moreover, in \GFtEt{} the corresponding system of linear (in)equalities is homogeneous, hence existence of rational solutions implies existence of integer solutions. Therefore, for \GFtEt{} the complexity of both problems drops to \TwoExpTime-complete~\cite{kpht:kieronski05,kpht:kp-ht17}.

The logic \UNFOEQ{},~i.e.~\UNFO{} with any number of equivalence relations retains the finite model property  and is decidable in \TwoExpTime~\cite{kpht:DanielskiK18}. 

In relation to the fluted fragment we point out that the reduction from $\FLv{m}$ to $\FLv{m-1}$ described in Sec.~\ref{sec:overview} does not disturb any unary or binary predicates,  and  
works whatever constraints are imposed on the interpretations of these predicates. As a result, decidability of the two-variable sub-fragment \FLv{2}{$k$E} ($k\leq 2$) implies decidability of \FL{$k$E}, and similarly for other semantic constraints considered in this section. 

We mention here the guarded fragment with {\em transitive guards}, \GF+TG, or with {\em equivalence guards}, \GF+EG, obtained 
by restricting the positions of atoms involving the distinguished transitive predicates (respectively, equivalences) to guards. 
These fragments include the image of the standard translation from propositional modal logic under the assumption that accessibility is a transitive relation (respectively, an equivalence relation).  
In this case, $\Sat(\GFt{+}EG)$ remains \NExpTime-complete \cite{kpht:kieronski05}, while $\Sat(\GFt{{+}TG})$ is already 
\TwoExpTime-complete \cite{kpht:st04,kpht:Kie03} (tight complexity bounds for finite satisfiability are established in \cite{kpht:kt18}). The complexity does not increase when moving to \GF+TG: both problems remain decidable in \TwoExpTime{}, see~\cite{kpht:st04} for satisfiability and~\cite{kr21} for finite satisfiability; in fact the same holds even for the equality-free \TGF{} with transitive guards~\cite{kpht:KieronskiM20,kr21}.
The crucial technique employed in the decidability proofs for all these logics is that of {\em tree unravellings} inspired by modal logics. It is shown that every satisfiable formula has a regular (usually infinite) model, where the distinguished predicates interact in a very limited way. These models are usually quite far from trees---for example, they have unbounded tree-width---but they admit finite description that suffices to reconstruct a valid regular model. In the finite case, additional techniques such as reduction to (integer) linear programming 
are employed to get good complexity bounds.

Turning finally to linear orders, the
satisfiability and finite satisfiability problems for \FOt{} in the presence of a single linear order are decidable in
\NExpTime, hence of the same complexity as pure \FOt{}~\cite{kpht:Otto01}. The proof employs the terminology and the normal form introduced for \FOt{}. The crucial observation is that non-royal elements of a model of a normal formula can be copied to obtain several consecutive realizations of the same 1-type. The proof shows that every satisfiable formula has a model consisting of some finite number of intervals, each of them built in a regular way. 
Moreover, when $\phi$ has a finite model, it has a regular model formed of a finite number of intervals of bounded size. 


For two linear orders,
decidability of finite satisfiability in \TwoNExpTime{} is shown in~\cite{kpht:zh16} (this bound is not known to be tight), and decidability of the satisfiability problem in~\cite{kpht:tz22}. 
In both papers, the domain of an ordered structure  with two underlying linear orders $<_1$ and $<_2$ is visualized  as a point set in the two-dimensional plane, where $<_1$ orders points along the $x$-axis, and $<_2$ along the $y$-axis. 
Both proofs employ an appropriate normal form and use an automata-based approach. 
For three linear orders,
both satisfiability and finite satisfiability are
undecidable~\cite{kpht:Kie2011}. 
The results for \FOt{} with linear orders apply to \GFt{} with linear orders, as linear orders trivially supply guards for all possible pairs of elements.
%

We conclude 
by mentioning that further combinations of the above decidable fragments with semantic constraints by adding counting quantifiers almost always lead to undecidability, two notable exceptions being \CtoE~\cite{kpht:ph15} and \FL{1T} with counting~\cite{kpht:p-ht23}. Decidability can be
restored---even in the presence of an arbitrary number of transitive
relations---by restricting the underlying logical syntax (see e.g.~\cite{kpht:ten05}), and a great variety of such languages have been studied under the rubric of \textit{description logics}; see~\cite{kpht:DLHandbook07} for a comprehensive account.

%% file: fixedPoints.tex
First-order logic cannot express recursive definitions. In particular, there is no first-order formula  
defining the reflexive-transitive closure of a binary relation~\cite{kpht:Fag75}. 
On the other hand, recursive constructions have successfully been added to 
 modal logic and related formalisms. 
For example, \textit{computation tree logic}, CTL allows one to make reachability assertions in modal frames via path quantification; or again,
the modal $\mu$-calculus, which subsumes CTL, offers a general mechanism for forming fixpoints in modal logic. 
Decidability of satisfiability for these logics was shown in~\cite{kpht:EH85}, and~\cite{kpht:StreetE89}, respectively;
both have the finite model property. In this section, we survey the possibilities for adding recursive constructions to first-order fragments discussed in the previous sections. 

We  recall the classical definitions of a transitive closure operator and fixpoint constructors (for a textbook treatment, see~\cite{kpht:EFlumFMT}).  For a formula $\phi$, we write $\phi(\bar{x})$ to indicate that the free first-order
variables in $\phi$ are among $\bar{x}$. If we write $\phi(\bar{x},\bar{y})$ we indicate that the tuples $\bar{x}$ and $\bar{y}$ are disjoint. 
 If we want to emphasize that there
are also free second-order variables $\bar{X}$, we write $\phi(\bar{x}, \bar{X})$. The transitive closure operator on a first-order formula $\phi(\bar{x}, \bar{y},\bar{z})$ with $|\bar{x}|=|\bar{y}|=k$, is written as
$$[TC_{\bar{x},\bar{y}}.\phi(\bar{x}, \bar{y},\bar{z})]\bar{t}_1 \bar{t}_2,$$
where $\bar{t}_1$, $\bar{t}_2$ are tuples of terms of length $k$. 
To define the semantics, we proceed as follows. Given a structure $\fA$, values $\bar{a}$ for $\bar{z}$ and $\bar{a}_i$ for $\bar{t}_i$, $i=1,2$, we construct the graph $G_{\bar{a}}$ on $A^k$ with the set of edges $\{(\bar{b}_1,\bar{b}_2)|\; \fA\models \phi(\bar{b}_1,\bar{b}_2,\bar{a})\}$. Then we write:
$$\fA\models [TC_{\bar{x},\bar{y}}.\phi(\bar{x}, \bar{y},\bar{a})]\bar{a}_1 \bar{a}_2 \text{\quad iff\quad } (\bar{a}_1,\bar{a}_2) \text{ is in the transitive closure of }G_{\bar{a}}.$$
%
In the above expression, $k$ is the {\em arity} of the transitive closure. 

%
Extensions of a fragment $\mathcal F$ of (first-order) logic by adding the transitive closure operator are denoted by ${\mathcal F}$(TC). 
{\em Transitive closure logic}, \FOTC{}, was introduced by N.~Immerman~\cite{kpht:Imm87} in the context of descriptive complexity theory.
The fragment \FO(TC$^k$) of  \FOTC{} is given by restricting the arity of the
transitive closure to length at most $k$. These fragments naturally induce the arity hierarchy \FO(TC$^1$) $\subseteq$ \FO(TC$^2$) $\subseteq$ \ldots\ which was proved strict for finite models~\cite{kpht:Gro96}; that is, \FO(TC$^{k+1}$) is strictly more expressive than \FO(TC$^k$).

The two-variable universal sentence $tr(R):=\forall x\forall y ( [TC_{x,y}.Rxy]xy\rightarrow Rxy)$ is true if and only if $R$ is a transitive relation. Hence, the formula
$tr(R) \wedge \forall x \neg Rxx \wedge \forall x\exists y Rxy$,
which is in the fragment \FOt(TC$^1$), is satisfiable but not finitely satisfiable.
%
The \FOt(TC$^1$)-sentence $\neg \exists x  [TC_{x,y}.Rxy]xx$ expresses acyclicity of a binary relation $R$ over arbitrary structures (thus, also well-foundedness of $R$ over finite structures)---a property that is not expressible in \FO{}. Well-foundedness over countably infinite structures is not expressible in \FOt(TC$^1$)~\cite{kpht:gor99}. 

Turning now to the more general fixpoint constructors, let $\Sigma$ be a signature and 
$\phi(x_1,\ldots,x_k,\bar{u},X,\bar{Y})$ a formula over $\Sigma$, where $X$ is a relational variable of arity $k$ and $\bar{Y}$ a sequence of relational variables not containing $X$. 
Let  $\fA$ be a $\Sigma$-structure,  $\bar{b}$ an interpretation of $\bar{u}$ in $A$, and $\bar{S}$ an interpretation of $\bar{Y}$ over $A$. Then $\phi,\fA,\bar{b}$ and $\bar{S}$ give rise to an operator $F_\phi(X): P(A^k) \rightarrow P(A^k)$ defined as follows:
$$F_\phi(R) = \{a_1,\ldots,a_k|\; \fA \models \phi(a_1,\ldots,a_k,\bar{b},R,\bar{S})\}.$$ 
%
Least fixpoint logic, \LFP{}
is 
the extension of \FO{} 
with the following rule:
\begin{quote}
	if $\phi(\bar{x},\bar{u},X,\bar{Y})$ is a formula in which $X$ is a free second-order variable of arity $|\bar{x}|$ that appears only positively in $\phi$, and $\bar{t}$ is a tuple of variables and constants of length $|\bar{x}|$, then $[\lfpp{\bar{x},X}{\bar{u}}{\phi}]\bar{t}$ is also a formula. 
\end{quote}
We call $\phi$ the {\em matrix} of the fixpoint formula; the free 
variables of $[\lfpp{\bar{x},X}{\bar{u}}{\phi}]\bar{t}$ are $\vars(\bar{t}) \cup (\vars(\phi) \setminus \{\bar{x},X\})$.

To define the semantics, we proceed as follows. 
Since $\phi(\bar{x},\bar{u},X,\bar{Y})$ is positive in $X$, $F_\phi(X)$ is a monotone operator on every $\Sigma$-structure with interpretations $\bar{b}$ for $\bar{u}$ and $\bar{S}$ for $\bar{Y}$. Hence, this operator has a unique {\em least fixpoint}, denoted $\phi^\infty(\fA,\bar{b},\bar{S})$, that can be obtained as the union of its fixpoint approximants $\phi^\kappa(\fA,\bar{b},\bar{S})$ over all ordinals $\kappa$, where: 
(i) $\phi^0(\fA,\bar{b},\bar{S}):=\emptyset$, 
(ii) $\phi^{\kappa +1}(\fA,\bar{b},\bar{S}):=F_{\phi}(\phi^\kappa(\fA,\bar{b},\bar{S}))$, and (iii) $\phi^\kappa(\fA,\bar{b},\bar{S}):=\bigcup_{\kappa'<\kappa} \phi^{\kappa'}(\fA,\bar{b},\bar{S})$ when $\kappa$ is a limit ordinal.  
Then we write:
$$\fA,\bar{b},\bar{S}\models [\lfpp{\bar{x},X}{\bar{u}}{\phi}]\bar{a} \text{\quad iff\quad } \bar{a}\in \phi^\infty(\fA,\bar{b},\bar{S}).$$
We emphasize the distinction between the free first-order variables $\bar{x}$ and $\bar{u}$, calling $\bar{x}$ the {\em fixpoint variables} and $\bar{u}$ the {\em parameter variables}. The interpretation of the parameter variables is fixed in the beginning of the fixpoint computation and does not change in the process.

Greatest fixpoints can be defined from least fixpoints by the well known duality: 
$\gfpp{\bar{x},X}{\bar{u}}{\phi}$ is equivalent to $\neg \lfpp{\bar{x},X}{\bar{u}}{\neg \phi[X / \neg  X ]}$, where $\phi[X / \neg  X ]$ is the formula obtained from $\phi$ by replacing each occurrence of $X$ by its negation. So, greatest fixpoints can be eliminated. Sometimes it is convenient to keep least and greatest fixpoints, for instance when working with formulae in negation normal form, where negations  are applied only to atomic propositions.

The logic \LFP{} satisfies the L\"{o}wenheim-Skolem property: every satisfiable \LFP{}-formula has a countable model. 
Moreover, we can embed modal $\mu$-calculus into \LFP{} with monadic fixpoints by extending the standard translation $(.)^\#$ of Sec.~\ref{sec:intro} with the clause
\begin{equation}
	(\mu_X.\phi)^\# := [\lfpp{x,X}{}{\phi^\#}] x.
	\label{kpht:example:mucalculus}
\end{equation}	
Note that in the above translation no parameter variables are needed. 
	The fixpoint formula
	\begin{equation}	
		\psi_{TC}(u,v):=[\lfpp{x,X}{v}{Rxv\vee \exists y (Xy\wedge Rxy)}]u
		\label{kpht:eq:FPdefTC1}
	\end{equation}
	computes the transitive closure of the binary relation $R$. It uses a unary fixpoint variable $X$ and one parameter variable $v$. 
	Equivalently, $\psi_{TC}(u,v)$ can be defined using a binary fixpoint and no parameter variables:
	\begin{equation}
		\tilde{\psi}_{TC}(u,v):=[\lfpp{xy,Y}{}{Rxy\vee \exists z (Yxz\wedge Rzy)}]uv. 
		\label{kpht:eq:FPdefTC}
	\end{equation}	
Formula~\eqref{kpht:eq:FPdefTC}  illustrates a general principle true for \LFP{}: it is always possible to eliminate parameters by increasing the arity of the defined fixpoint predicates and passing the parameters in question explicitly in the fixpoint. However, the presence of parameter variables becomes important in some of the fragments of \LFP{} discussed below. 

In view of the undecidability results for extensions of \FOt, \GFt{} and \FLv{2} with transitive relations (cf.~Section~\ref{sec:semanticConstraints}), we see that adding just unary transitive closure to any of the logics \FOt, \GFt{}, \FLv{2} leads to undecidability of both satisfiability and finite satisfiability. 
Moreover,  since transitive closure of a binary relation can be defined using fixpoints as shown in~\eqref{kpht:eq:FPdefTC1} and~\eqref{kpht:eq:FPdefTC}, the same holds for \FOt{} extended  by monadic fixpoints with parameter variables or by non-monadic fixpoints. In fact, it was shown that 
the satisfiability and finite satisfiability problems are both undecidable for \FOt{} with just monadic fixpoints and without parameters, using a reduction from an undecidable  tiling problem~\cite{kpht:gor99}. Regarding the fragment \UNFO{}, the addition of
non-monadic fixpoints is shown also to yield a logic undecidable for satisfiability and finite satisfiability, 
using a reduction from the containment problem for Datalog~\cite{kpht:stc13}.

Fixpoint extensions of guarded logics turned out to be more robust. E.~Gr\"{a}del and I.~Walukiewicz~\cite{kpht:gw99} studied a fixpoint extension of \GF{} and showed that even though it does not retain the finite model property, it retains a (generalized) tree model property that, similarly to the case of pure \GF{}, allows one to concentrate on models resembling trees.  
They observed that to preserve {\em guardedness}, fixpoint variables and fixpoint predicates cannot appear in guards. 
Indeed, for any $k\geq 1$ and any tuple $\bar{x}$ of $k$ variables,  the fixpoint predicate $[\gfpp{\bar{x},U}{}{true}]$ (where $true$ stands for any tautology) defines the universally true $k$-ary relation that could serve as trivial guards making full first-order quantification available. 

The fixpoint extensions of \GF, \UNFO{} and \GNFO{} (denoted \GFP, \UNFP, and \GNFP) extend the base logic by 
allowing  
fixpoint formulas of the shape 
\begin{quote}
 $[\lfpp{\bar{x},X}{}{gdd(\bar{x})\wedge \phi(\bar{x},X,\bar{Y})}]\bar{t}$,
\end{quote}
where: 
(i) second-order
variables like $X$ cannot be used as guards; (ii)
unguarded parameters are disallowed; and
 (iii) $gdd(\bar{x})$
expresses that the fixpoint variables $\bar{x}$ are guarded by an atom from the original signature (it can be understood as an abbreviation for the disjunction of existentially quantified relational atoms involving all of the variables in $\bar{x}$). 
In \UNFP, there is an additional
requirement that $\bar{x}$ has at most one variable, so only unary or
0-ary predicates can be defined. \GNFP{} subsumes both \GFP{}
sentences and \UNFP{} formulas. 
%
In \GFP{} and \UNFP{}, omitting $gdd(\bar{x})$ does not change the expressivity of
the logic; however, in \GNFP{} this guardedness condition must be explicitly enforced.

 Let $\Sigma=\{R\}$ with $R$-binary, let 
 $\phi(x,X)=\neg \exists y\, (Ryx \wedge \neg Xy)$,  
 and  
	let $\fA$ be a $\Sigma$-structure and $b\in A$.  
	We have $\fA\models [\lfpp{x,X}{}{\phi}]b$ if and only if $b$ has only finitely many $R$-predecessors in $\fA$, in particular $b$ does not lie on an $R$-cycle.  
	Now, the sentence 
	\begin{equation}
	\forall x \exists y Rxy \wedge \forall x [\lfpp{x,X}{}{\phi}]x
	\label{kpht:eq:FO2FPinf}
	\end{equation}
	is  in \GFP{} and in \UNFP. It is satisfiable, for instance by $\N$ with $R$ interpreted as the successor relation, but has no finite models. 	


Each of the above fixpoint guarded logics retains decidability of the satisfiability problem. 
In each case, the argument relies on showing that the logic possesses the {\em tree-like model property}: whenever there
is a satisfying model for a formula,  then there is a model
with a {\em tree decomposition} of some bounded tree width (see discussion following Theorem~\ref{kpht:theo:gf}). 

\begin{theorem} 
	\GFP{} and \GNFP{} (hence, also \UNFP{}) have the tree-like model property: if $\phi$ is
	satisfiable, then $\phi$ is satisfiable over countable structures of tree-width
	$(width(\phi)-1)$.
	\label{kpht:th:treemodelproperty}
	\end{theorem}
The width of $\phi$, denoted $\width(\phi)$, is the maximum number
of free variables of any subformula of $\phi$. 
The proof uses a standard technique, involving an unravelling
based on a notion of guarded (guarded negation) bisimulation.

Theorem~\ref{kpht:th:treemodelproperty} provides several routes to prove that satisfiability in the corresponding logic is decidable. One is to reduce the problem to yet richer logic, {\em guarded second-order logic}, GSO~\cite{GHO02}. In GSO, second-order quantification is interpreted only over guarded relations, i.e.~over relations where every tuple in the relation is guarded by some predicate from the signature. The logics \UNFP, \GNFP, and \GFP{} can all be translated into GSO.  
As shown in~\cite{GHO02}, 
a GSO formula can be translated into
equivalent MSO formula over encodings of its tree-like models. Satisfiability for MSO over trees is decidable by Rabin's celebrated result~\cite{kpht:rabin1969}. This method is elegant, but does not give good complexity bounds. 

%


A second route to proving satisfiability of guarded fixpoint logics is via reduction to `smaller' logics. For example, 
L.~Segoufin and B.~ten Cate~\cite{kpht:stc13} showed a reduction that, given an \UNFP-formula $\phi$, constructs in exponential time a formula $\phi'$ in the $\mu$-calculus with backward modalities such that $\phi$
has a (finite) model iff $\phi'$ has a (finite) model. As mentioned in Sec.~\ref{kpht:sec:unf}, the same reduction allows one to prove the finite model property of \UNFO{} and the tree-like model property of \UNFP{}.



Optimal upper complexity bounds for all guarded fixpoint logics from  this section can be obtained via tree automata. 
The argument uses the tree-like model property and shows that for a given  
formula $\phi$ one can create a tree automaton ${\mathcal A}_{\phi}$ which is
non-empty exactly when $\phi$ is satisfiable. For the automata constructions,
it is convenient to work with formulas in {\em normal form} that can be obtained in a canonical way. 
%
%
%
In \GNFP{} the normal form highlights the fact that
\GNFP{} formulas can be built up from UCQ-shaped formulas using guarded negation and guarded fixpoints. The width of a \GNFP-formula is the maximum number of free variables used in any subformula after the formula is converted into normal form. 


\begin{theorem}[Automata for Satisfiability, \cite{kpht:BenediktCCB15}] Let $\phi$ be a
	\GNFP-sentence  in normal form.  
	Then there exists a 2-way alternating parity
	tree automaton ${\mathcal A}_{\phi}$ such that $\phi$ is satisfiable iff 
	$L({\mathcal A}_{\phi}) \neq \emptyset$,
	where the language $L({\mathcal A}_{\phi})$ is the set of tree representations  of models of $\phi$ of tree-width $(\width(\phi){-}1)$.
	The size of ${\mathcal A}_{\phi}$ is doubly exponential in $|\phi|$, but the
	number of states is exponential in $|\phi|$. The number
	of priorities  is linear in $|\phi|$.
	\label{kpht:gnfpSat}
\end{theorem}

	Nonemptiness for 2-way alternating parity tree automata can be tested in time
	exponential in the number of states and number of priorities~\cite{kpht:Vardi98}.
	Hence, 	Theorem~\ref{kpht:gnfpSat} provides a direct proof of
	the \TwoExpTime{} upper bound for satisfiability of \GNFP. Moreover,
	when applied to fixed-width \GFP, the same construction
	demonstrates the optimal \ExpTime{} bound known from earlier work by Gr\"{a}del and Walukiewicz~\cite{kpht:gw99}.
	
	The above mentioned decidability proofs do not work for finite satisfiability, since tree-like models are usually infinite (and in some sense acyclic). 
	If we restrict attention to finite structures, then, in general, acyclicity may not be achievable, and decidability proofs for finite satisfiability are usually more complicated. Decidability of the finite satisfiability problem of \GFP{} in \TwoExpTime{} was shown by V.~B\'ar\'any and M.~Boja\'nczyk in~\cite{kpht:BaranyB12}. B{\'{a}}r{\'{a}}ny {\em et al.} showed in~\cite{kpht:bcs15} that the finite satisfiability problem for \GNFP{} can be reduced to the finite
	satisfiability problem for \GFP{}. 
	The translation may give
	rise to an exponential blow-up in the size of the formula, but
	it preserves the formula's width that suffices to get tight complexity bounds. 
Thus we have	
	\begin{theorem}The problems $\Sat{(\GFP)}$, $\Sat{(\GNFP)}$, $\FinSat{(\GFP)}$ and\linebreak
		$\FinSat{(\GNFP)}$ 	are \TwoExpTime-complete. \textup{(}Hence, so are $\Sat{(\UNFP)}$ and  $\FinSat(\UNFP)$.\textup{)}
	\end{theorem}
	
	Let us now return to the syntactic constraints imposed on \GF{}, \UNFP{} and \GNFP{}. 
	Formula~\eqref{kpht:eq:FPdefTC1},
	defining the transitive closure of a binary relation, uses parameter variables that are not allowed in the guarded fixpoint logics considered above.   The equivalent parameter-free formula~\eqref{kpht:eq:FPdefTC} is not in \UNFP{} as it uses a binary fixpoint, and it is not in \GNFP{} as the matrix formula does not guard the variables occurring in $Y(x,z)$. Since \UNFP{} with non-monadic fixpoints is undecidable, it is worth considering extensions of our guarded logics where parameter variables are allowed. Formally, we write formulas of the following shape
	\begin{quote}
		$[\lfpp{\bar{x},X}{\bar{u}}{gdd(\bar{x})\wedge \phi(\bar{x},\bar{u},X,\bar{Y})}]\bar{t}$, 
	\end{quote}
	and denote the corresponding extension of \GNFP{} by \GNFPUP; similarly, for other fragments. 
	In \GNFPUP, as before, the relations defined using a fixpoint 	operator cannot be used as guards. The parameters $\bar{u}$ are not required to be guarded in the fixpoint
	definition. However, for the purposes of negation, parameters are
	treated like other variables and must be guarded. For example, if
	$\alpha(\bar{x})$ is an atomic formula over $\Sigma$, and $X$ identifies a fixpoint with
	parameters $\bar{u}$, then $\alpha(\bar{x}) \wedge \neg X \bar{x}$ is not permitted, since $X$ implicitly
	uses parameters $\bar{u}$ and (bearing in mind $\vars(X \bar{x})=\bar{x} \cup \bar{u}$) these parameters are not guarded by $\alpha$. 
%
%
%
%
%
	The 
	formula~\eqref{kpht:eq:FPdefTC1} 
obviously is in \UNFPUP, hence, also in \GNFPUP. 

Adding parameters to \GFP{} does not increase expressivity, because in \GFP{} parameters can be eliminated using fixpoints of higher arity. This is in contrast to \UNFPUP{}. For instance, the \UNFO(TC$^1$)-formula 
$\exists y ([TC_{x,y}.Rxy]xy \wedge [TC_{x,y}.Sxy]xy)$ can be expressed in \UNFPUP{} but it is not expressible in \GNFP{} (hence, also not in \UNFP),  which can formally be shown using appropriate bisimulations, see~\cite{kpht:bbb2016} (and~\cite{kpht:stc13}). 

The logic \GNFPUP{} was studied by M.~Benedikt, P.~Bourhis and M. Vandem Boom in~\cite{kpht:bbb2016}. 
They showed 
 that the tree-like model property from Theorem~\ref{kpht:th:treemodelproperty} 
and the automata approach from Theorem~\ref{kpht:gnfpSat} can be adapted to \GNFPUP{} even when individual constants are permitted in the signature. However, here the complexity is controlled by an additional factor called the {\em parameter depth} of the formula: informally, this is a
number that measures the number of times we change parameters
while passing from a formula to a subformula. 
For the satisfiability problem elementary complexity bounds are provided for each parameter depth; the complexity
is non-elementary (but still primitive recursive) when the
depth is not restricted. Each parameter depth includes formulas of arbitrary quantifier alternation.

\begin{theorem}[\cite{kpht:bbb2016}] \GNFPUP{} has the tree-like model property: if $\phi$ is
	satisfiable, then $\phi$ is satisfiable over countable structures of tree-width
	$(width(\phi)-1)$. Moreover, satisfiability for $\phi$ in \GNFPUP{} is decidable in
	$(pdepth(\phi) + 2){-}\ExpTime$.\label{kpht:th:GNFPUP_SAT}
\end{theorem}
%

Returning to logics obtained by adding the transitive closure operator, and
recalling once again the formula~\eqref{kpht:eq:FPdefTC1}, it is straightforward to check that every formula of \UNFO(TC$^1$) (without parameters)
can be translated in polynomial time to an equivalent formula in \UNFPUP{}.
In order to get a similar translation from \GNFTC{} into \GNFPUP{} we officially impose a syntactic restriction guarding the TC-operator in \GNFTC: 
\begin{quote}
if $\phi(\bar{x}, \bar{y})\in \GNFTC$ with $|\bar{x}|=|\bar{y}|$, then
	$[TC_{\bar{x},\bar{y}}.gdd(\bar{x})\wedge gdd(\bar{y})\wedge \phi(\bar{x}, \bar{y})]\bar{t}_1\bar{t}_2\in \GNFTC$.
\end{quote}
According to the above definition \UNFO(TC$^1$) is a fragment of \GNFTC. One can also  easily translate \GNFTC{} formulas into \GNFPUP{} formulas. 
Such formulas can reach arbitrary pdepth levels.  
 Theorem~\ref{kpht:th:GNFPUP_SAT} yields decidability of \GNFTC{}, however, it provides no elementary complexity bound. The same is true for \UNFPUP.

In~\cite{kpht:FFNLICS2026} it is shown that the (finite) satisfiability problem for \GNFTC{} in the absence of individual constants can be reduced in polynomial time to the corresponding problem for \UNFO(TC). Moreover, the satisfiability problem for \UNFO(TC) is shown decidable in \TwoExpTime{}, again by a reduction to the non-emptiness problem for two-way alternating parity automata.  So, finally, we have 
\begin{theorem}
The satisfiability problem for \GNFO(TC) is \TwoExpTime-complete. 
\end{theorem}

%
Decidability of the finite satisfiability problems for \GNFPUP{}, \UNFO(TC$^1$) as well as \GNFTC{} remain open.

%% file: beyondSat.tex
In this section we overview some results on other problems related to satisfiability.


We mentioned in Sec.~\ref{kpht:sec:intro} the problem of (\emph{finite}) \emph{entailment}: given sentences $\phi$ and $\psi$, is every (finite) model of $\phi$ also a model of $\psi$? If so, we say that $\phi$ (\emph{finitely}) \emph{entails} $\psi$ and write $\phi \models \psi$
($\phi \models_{\tiny \text{fin}} \psi$).
In fragments closed under conjunction and negation this problem reduces to (finite) unsatisfiability: $\phi \models \psi$ ($\phi \models_{\tiny \text{fin}} \psi$) iff $\phi \wedge \neg \psi$
is (finitely) unsatisfiable. Hence, in the logics discussed in this chapter, the (finite) entailment problem is of the same complexity as the complement of 
the (finite) satisfiability problem.

Perhaps a more interesting situation is when  $\phi$ and $\psi$ do not necessarily belong to the same fragment.
A particularly important scenario of this kind is when $\psi$ is a \emph{boolean conjunctive query} (existentially closed conjunction of atoms), or a union of conjunctive queries, UCQ. 
Motivations to study query entailment come from database theory and description logics. In those fields, $\phi$ is the conjunction of some ground facts (representing a database; called an ABox in description logics) and some constraints describing additional knowledge (called TBox in description logics).

Regarding the main fragments discussed in this chapter, the situation is relatively simple: we already saw in Theorem \ref{t:gfqueries} that (finite) UCQ-entailment is decidable and \TwoExpTime-complete when $\phi$ is in \GF{} \cite{kpht:bgo14}. 
On the negative side, (finite) CQ-entailment was shown undecidable for \FOt{} by Rosati \cite{kpht:Rosati07}. As his 
proof works already for \FOt{} $\cap$ \FL,  it also gives undecidability for \FL, \TGF{} and \AF{}.
We also noticed that the two remaining main fragments, \UNFO{} and \GNFO{}, can express UCQs and their negations, whence (finite) UCQ-entailment reduces to (finite) satisfiability in that case.
Similar have been obtained for variants of the logics considered above. Gottlob, Pieris and Tendera showed undecidability of UCQ-query entailment for \GFt{}+TG \cite{kpht:GottlobPT13} and Bednarczyk and Kieroński \cite{kpht:BK25} strengthened this results to (finite) CQ-entailment for \GFt+TG.
Bednarczyk \cite{kpht:bednarczyk} identified a \emph{forward}
fragment of \GF{} and proved that its UCQ-entailment  is \ExpTime-complete,  easier than for full \GF{}.
Pratt-Hartman \cite{kpht:ph23} proved that (finite) query entailment is \TwoExpTime-complete for the two-variable guarded fragment with counting quantifiers.
Zheng and Schmidt \cite{ZhengS20} proposed a resolution-based procedure for CQ-entailment for the Horn-fragment of the loosely guarded fragment.
Sometimes, even wider classes of queries are considered, e.g., Jung et al.~proved decidability of entailment of \emph{regular path expressions}
for \UNFO{} \cite{kpht:JungLMS2018}.
 
There is an extensive body of literature on query entailment in description logics, that cannot be discussed here; 
the interested reader is referred to \cite{kpht:CalvaneseGL88,kpht:CalvaneseGLLR07,kpht:lutz08,kpht:g+al08,kpht:OrtizS12}.


An important property of logical fragments closely related to the issues addressed in this chapter 
is Craig interpolation. A logic $\cL$ has the {\em Craig interpolation property} (CIP), if for all formulas $\phi$ and $\psi$ of $\cL$ such that $\phi\models \psi$, there exists a formula $\chi$ of $\cL$, called the {\em interpolant}, for which $\phi\models\chi$, $\chi\models \psi$ and all non-logical symbols occuring in $\chi$ occur in both $\phi$ and $\psi$. The CIP is regarded as a `nice' model-theoretic property of a logic~\cite{kpht:avbn98}. An important consequence of the CIP is the {\em Projective Beth Definability Property} (PBDP), which states
that, if a relation is implicitly definable over symbols in a signature $\Sigma$, then it is explicitly definable over $\Sigma$. From an algorithmic viewpoint, the CIP and PBDP are of interest because they reduce existence problems to validity checking: an interpolant exists if and only if an implication is valid, and an explicit definition exists if and only if a straightforward formula stating implicit definability is valid.
The interpolant and explicit definition existence problems are thus not harder than validity. 

First-order logic and many standard normal modal logics like 
K, T, K4, S4 and S5 enjoy the CIP. 
However, three from the basic decidable fragments studied in this chapter, despite of being generalizations of modal logic, lack CIP. This is the case for \FOt{}~\cite{kpht:Com69,kpht:Pigozzi1971}, 
\GF{}~\cite{kpht:HM02} and \FL{}~\cite{kpht:bj22}. The same  holds for \Ct~\cite{kpht:JW21}. 
On the other hand, the CIP is enjoyed by both \UNFO~\cite{kpht:stc13} and \GNFO~\cite{kpht:BBtC13}. Moreover, \GNFO{} is actually proven to be the smallest natural extension of \GF{} that enjoys the CIP~\cite{kpht:tCateC25}. 
It is also known that \GFt{} has  the CIP~\cite{kpht:HM02}, the intersection of \FL{} with \GF{}  has CIP~\cite{kpht:bj22} and the intersection of the uniform one-dimensional fragment, \UFOne{}, with \GF{} has CIP~\cite{kpht:j22}.

For logics that do not enjoy the CIP and PBDP a natural question is decidability (and complexity) of deciding the existence of interpolants or explicit definitions. 
Both problems have been studied for \GF{} and \FOt{} in~\cite{kpht:JW21}. It is shown that the explicit \GF-definability and the \GF-interpolant existence problems are both \ThreeExpTime-complete
in general, and \TwoExpTime-complete if the arity of relation
symbols is bounded by a constant $c \geq 3$, hence, exactly one exponential harder than validity. 
If the arity of symbols is bounded by
two, the corresponding fragment of \GF{} enjoys both CIP and
PBDP [35] and so interpolant and explicit definition existence
are \ExpTime-complete. 
For \FOt, it is shown that the explicit \FOt-definability and the \FOt-interpolant
existence problems are in \textsc{co-}\TwoNExpTime{} and \TwoExpTime-hard. Hence, it follows that all
these problems are harder than validity, unless \textsc{co-}\NExpTime = \TwoExpTime. 
%
Many more specialized results for variants of interpolation and definability can be found e.g.~in~\cite{kpht:BenediktBB17,kpht:BenediktCB15} and the references therein.